\documentclass[floatfix,lengthcheck,showpacs,amssymb,amsmath,amsfonts,twocolumn,nofootinbib,longbibliography,superscriptaddress]{revtex4-2}
\usepackage{epsfig}
\usepackage[table,dvipsnames]{xcolor}
\usepackage{bm}
\usepackage{latexsym}
\usepackage{natbib}
\usepackage{url}
\usepackage{orcidlink}
\usepackage[T1]{fontenc}
\usepackage{lmodern}
\usepackage{amsfonts,amssymb,amsmath}
\usepackage{graphicx}
\providecommand{\bibinfo}[2]{#2}

\usepackage{psfrag}
\usepackage[normalem]{ulem}
\usepackage{enumitem}
\usepackage{mathrsfs}
\usepackage[dvipsnames]{xcolor}
\usepackage[utf8]{inputenc}
\usepackage{comment}
\usepackage{wrapfig}
\usepackage{balance}
\usepackage{amssymb}
\hypersetup{
  colorlinks=true,
  linkcolor=red,   
  citecolor=red,    
  urlcolor=red,        
  filecolor=red         
}
\usepackage{booktabs}
\usepackage{cleveref}
\allowdisplaybreaks

\usepackage{booktabs}

\def\be{\begin{equation}}
\def\ee{\end{equation}}
\def\bea{\begin{eqnarray}}
\def\eea{\end{eqnarray}}

\makeatletter
\let\old@tabular\@tabular
\makeatother

\begin{document}

\title{Early Warning and Dynamical Tuning for Cosmic Explorer}

\author{Aleyna Aky\"uz\orcidlink{0000-0001-7248-951X}}
\email[Corresponding author: ]{aakyuz@syr.edu}
\affiliation{Department of Physics, Syracuse University, Syracuse, NY 13244, USA}

\author{{Alexander H. Nitz}\orcidlink{0000-0002-1850-4587}}
\affiliation{Department of Physics, Syracuse University, Syracuse, NY 13244, USA}

\date{\today}
 
\begin{abstract}
Cosmic Explorer (CE), a next-generation gravitational-wave observatory, is expected to achieve an order-of-magnitude improvement in sensitivity over current detectors through technology improvements and significantly longer arms. Its science goals, however, favor different ranges of gravitational-wave frequency, or bands. For example, population III binary black holes (BBH) need sensitivity below $\sim$10 Hz, while tidal constraints on the neutron star equation of state need it above $\sim$800 Hz. As CE's optics can boost one band only at another's expense, no single tuning optimizes both. We investigate dynamical tuning, in which a detector switches between low-frequency and broadband configurations upon pre-merger detection rather than fixing one tuning per run. Because switching relies on early warning, we simulate a five-year binary neutron star (BNS) population and find that low-frequency-tuned networks detect up to $\sim$1.5 times more sources than the 40 km + 20 km baseline at warning times below $\sim$5 min. We model the transition via the stationary phase approximation, varying switch time and duration. For the 100 loudest BNS sources, a dynamically tuned detector stays low-frequency-tuned for nearly the whole inspiral yet measures tidal deformability almost as well as a broadband one. This is true even for the slowest (100 s) switch, costing $\sim$0.2\% of observing time. BBH signals are already optimized by the low frequency configuration due to their lower merger frequencies. The previously considered 20 km post-merger tuning adds little for BBH detection or BNS post-merger detectability. For a fixed 60 km total arm length, a 40 km + 20 km network matches or outperforms two 30 km detectors on most metrics. Dynamical tuning successfully balances competing science goals, though its hardware feasibility remains to be demonstrated.
\end{abstract}

\maketitle

\section{Introduction}

Since the first direct detection of gravitational waves by the Laser Interferometer Gravitational Wave Observatory (LIGO) in 2015 \cite{LIGOScientific:2016aoc}, the gravitational wave catalog has expanded significantly. The latest O4b catalog now contains 390 confident compact binary coalescence detections \cite{LIGOScientific:2026wfs}, including binary black hole (BBH), binary neutron star (BNS), and neutron star–black hole (NSBH) systems. These observations have enabled precise measurements of source astrophysical parameters and provide unprecedented insight into the population properties of compact binaries \cite{KAGRA:2021duu, LIGOScientific:2025pvj, LIGOScientific:2026ctl}. In addition, exceptionally loud event GW250114, have allowed increasingly stringent tests of general relativity \cite{LIGOScientific:2020tif, Ghosh:2022xhn, LIGOScientific:2025obp} and Hawking's area law \cite{Isi:2020tac, LIGOScientific:2025rid}.

The first observation of a BNS merger, GW170817 \cite{LIGOScientific:2017vwq}, was made in 2017, and was followed by a short gamma-ray burst (GRB) detected 1.7 seconds later \cite{Goldstein:2017mmi, Savchenko:2017ffs, Valenti:2017ngx, LIGOScientific:2017ync}. This groundbreaking discovery marked a significant milestone in understanding the astrophysics of BNS systems, the behavior of dense matter under extreme conditions \cite{Tews:2018iwm, LIGOScientific:2018cki, LIGOScientific:2018hze, Annala:2017llu, De:2018uhw, Most:2018hfd}, the nucleosynthesis of heavy elements via the r-process \cite{Kasen:2017sxr, Pian:2017gtc, Drout:2017ijr, Cowperthwaite:2017dyu, Tanvir:2017pws, Watson:2019xjv}, and the nature of gravity \cite{LIGOScientific:2018dkp, LIGOScientific:2017zic, Ezquiaga:2017ekz, Creminelli:2017sry, Baker:2017hug}. However, GW170817 remains the only event with a confidently detected electromagnetic counterpart, and achieving further advances requires detecting additional and louder BNS mergers with electromagnetic counterparts \cite{Mills:2017urp}.

Next-generation gravitational-wave observatories will detect large populations of GW170817-like events \cite{Gupta:2023lga, Srivastava:2022slt, Branchesi:2023mws, Iacovelli:2022bbs, Ronchini:2022gwk}, enabled by their ability to observe BNS mergers out to cosmological distances \cite{Hall:2019xmm, ET:2019dnz, Evans:2023euw} and provide precise sky localization \cite{Gupta:2023lga, Nitz:2021pbr, Chan:2018csa, Hu:2023hos, Mills:2017urp}, enabling efficient electromagnetic follow-up campaigns. At present, there are two efforts toward third-generation ground-based detectors. The first is Cosmic Explorer (CE) \cite{Reitze:2019iox}, planned to be located in the United States and serving as the primary focus of this work. The second is the Einstein Telescope (ET) \cite{Punturo:2010zz}, which is planned to be located in Europe. These detectors are expected to be approximately an order of magnitude more sensitive than Advanced LIGO \cite{LIGOScientific:2014pky} and VIRGO \cite{VIRGO:2014yos}, with arm lengths up to ten times longer \cite{Evans:2021gyd}.

An important element of electromagnetic follow-up for next-generation observatories will be the ability to detect sources prior to merger and issue rapid alerts to the astronomical community, allowing telescopes to observe the source at the time of merger \cite{Hu:2023hos, Messick:2016aqy, Magee:2021xdx, Borhanian:2022czq, Cannon:2011vi, Sachdev:2020lfd, Nitz:2020vym}. With next-generation observatories, this early-warning capability may extend to hours before merger \cite{Chan:2018csa, Nitz:2021pbr, Banerjee:2022gkv}. Early warning is important for observing prompt emissions such as short GRBs like the one associated with GW170817, which carry valuable information about relativistic jet structure and the connection between BNS mergers and short GRBs \cite{Hayes:2019hso, Beniamini:2018uwo, Mooley:2018qfh, Ghirlanda:2018uyx, Troja:2017nqp, Nakar:2019fza}. Pre-merger alerts would also enable the detection of theoretically predicted precursor emissions arising from magnetospheric interactions and neutron star crust cracking \cite{Wang:2021msh, Corsi:2024vvr, Tsang:2011ad, Hansen:2000am, Palenzuela:2013hu}, helping to constrain the physical mechanisms driving BNS mergers.

CE has a broad range of science goals including creating early warning alerts to the astronomy community for detecting short GRBs as presented by \citet{Evans:2023euw}. Achieving multiple science goals simultaneously is challenging, as they require sensitivity in different frequency ranges. For instance, detecting BBH mergers originated from the first generation of starts requires high sensitivity below $\sim$ 10 Hz \cite{Santoliquido:2023wzn, Kinugawa:2014zha, Ng:2020qpk}. These mergers are important for understanding the population properties of the first generation of stars \cite{Kinugawa:2014zha}, known as Population III stars. In contrast, constraining the neutron star equation of state, which is crucial for understanding dense matter in the universe, requires sensitivity above $\sim$800 Hz \cite{Flanagan:2007ix, Hinderer:2009ca, Damour:2012yf}. To address these competing requirements, different frequency tunings are being considered \cite{Srivastava:2022slt, Evans:2021gyd}. However, these tunings introduce scientific trade-offs. To balance them, previous studies \cite{Srivastava:2022slt} have suggested switching between sensitivity configurations across observing runs. This strategy would allow CE to tailor its sensitivity to specific scientific objectives such as emphasizing population studies during one run and high density matter physics in another run, thereby maximizing the scientific output of the observatory over its lifetime.

In this work, we explore a hypothetical scenario in which detector configurations can be switched dynamically in response to incoming signals, and investigate how well different science goals can be achieved with various detector networks, both with and without this capability. This idea has previously been studied in a theoretical context \cite{Simakov:2013uza, Meers:1993sw}. Such dynamic tuning may be more feasible for next-generation observatories, since early-warning times can extend to hours before merger, providing sufficient time to respond to the signal and adjust detector sensitivity. We assess whether the potential advantages justify the development of such technology and whether it can address multiple science goals simultaneously. We consider switching between configurations for different lengths of time and at different points during the signal. We compare dynamically tuned detector networks with static networks using several key metrics, including the detectability of distant BBH and BNS sources and constraints on tidal deformability. Together, these subset of metrics provide a representative basis for evaluating detector performance.

\section{Network Tunings and Configurations}
\label{sec:data}

We evaluate the scientific potential of next-generation ground-based gravitational-wave observatories and their associated global networks across multiple metrics. Current next-generation efforts include the US-led Cosmic Explorer (CE) \cite{Reitze:2019iox} and the European led Einstein Telescope (ET) \cite{Punturo:2010zz}. ET is envisioned as an underground triangular facility \cite{Punturo:2010zz} \footnote{Alternative configurations with two L-shaped detectors are also under consideration for ET \cite{Branchesi:2023mws, Iacovelli:2024mjy, Maggiore:2024cwf, Caporali:2025mum}, but no official design choice has been made yet; we therefore adopt the triangular configuration in this work.}. Both next-generation designs feature arms significantly longer than those of current-generation facilities \cite{Reitze:2019iox}. The reference CE proposal consists of two L-shaped detectors with arm lengths of 40 km and 20 km \cite{Evans:2023euw}, which we adopt as our baseline while exploring various frequency tunings, arm lengths, and network combinations.

\subsection{Frequency Tunings}

In addition to the baseline CE design, each detector can be configured with distinct tunings that prioritize different regions of the frequency spectrum to address specific science goals \cite{Evans:2023euw}. The sensitivities of these tunings are quantified by the power spectral densities (PSDs), ${S_n(f)}$, which measure the noise in a detector. The detectability of a signal, $\tilde{h}(f)$, is commonly characterized by optimal signal to noise ratio ($\text{SNR}_{opt}$), which is calculated as

\begin{equation}
    \text{SNR}^2_{opt} = 4 \int_0^\infty \frac{|\tilde{h}(f)|^2}{S_n(f)} \, df \,.
    \label{equation:snr}
\end{equation}

A smaller ${S_n(f)}$ corresponds to lower noise and therefore better sensitivity at that frequency; sources with more signal power in well-resolved frequency bands contribute more to the total SNR.

By adjusting the interferometer's optical configuration, the detector PSD can be reshaped to favor different science goals \cite{Srivastava:2022slt, Meers:1993sw, Simakov:2013uza}. For example, we explore a high-frequency-tuned configuration that is expected to enhance the sensitivity in the $\sim$1–3 kHz band, which is particularly important for detecting post-merger signals from BNS mergers, whose emission is expected to peak around $\sim$2 kHz \cite{Bauswein:2011tp, Takami:2014zpa, Bernuzzi:2015rla}. This tuning can be achieved by modifying the transmissivity of the signal recycling mirror (SEM), changing the length of the signal extraction cavity (SEC), or both \cite{Srivastava:2022slt, Ackley:2020atn}. However, these changes reduce the detector sensitivity at lower frequencies while enhancing its performance in the kHz regime relevant for post-merger studies \cite{Ackley:2020atn, Buonanno:2001cj}.

Similarly, some detectors also support a low frequency tuning. As with the post-merger-tuned configuration, this tuning is achieved by modifying the interferometer bandwidth, but in this case it is optimized to enhance sensitivity below $\sim$300 Hz \cite{Srivastava:2022slt}. The resulting improvement in low-frequency sensitivity improves the early warning capability but it comes at the expense of reduced sensitivity above $\sim$300 Hz, which degrades constraints on tidal deformability, a parameter that is primarily measured from the late inspiral signal around $\sim$800 Hz \cite{Flanagan:2007ix, Hinderer:2009ca, Damour:2012yf}.

\subsection{Detector Networks}

Previous studies \cite{Srivastava:2022slt, Evans:2021gyd, Martynov:2019gvu} have shown that high frequency configurations perform best for 20 km arm length detectors and low frequency tunings work best for 30 to 40 km arm length detectors \cite{Srivastava:2022slt, Evans:2021gyd}. We consider detector networks composed of different CE tunings and together with the ET and LIGO–India operating at $A^\#$ sensitivity \cite{LIGO_T2300041}, as summarized in Table~\ref{tab:ce_static_configs}. Throughout this work, all networks are referred to by the abbreviations defined in Table~\ref{tab:ce_static_configs}.

For CE, two fiducial locations are chosen: one off the coast of Washington state and the other off the coast of Texas, following \citet{Evans:2023euw}. For LIGO–India (A) \cite{Saleem:2021iwi}, the location information is taken from \citet{LIGO_T2000158}. For ET, the current Virgo location \cite{VIRGO:2014yos} is used.

\begin{figure}[t]
    \centering
    \includegraphics[width=\columnwidth]{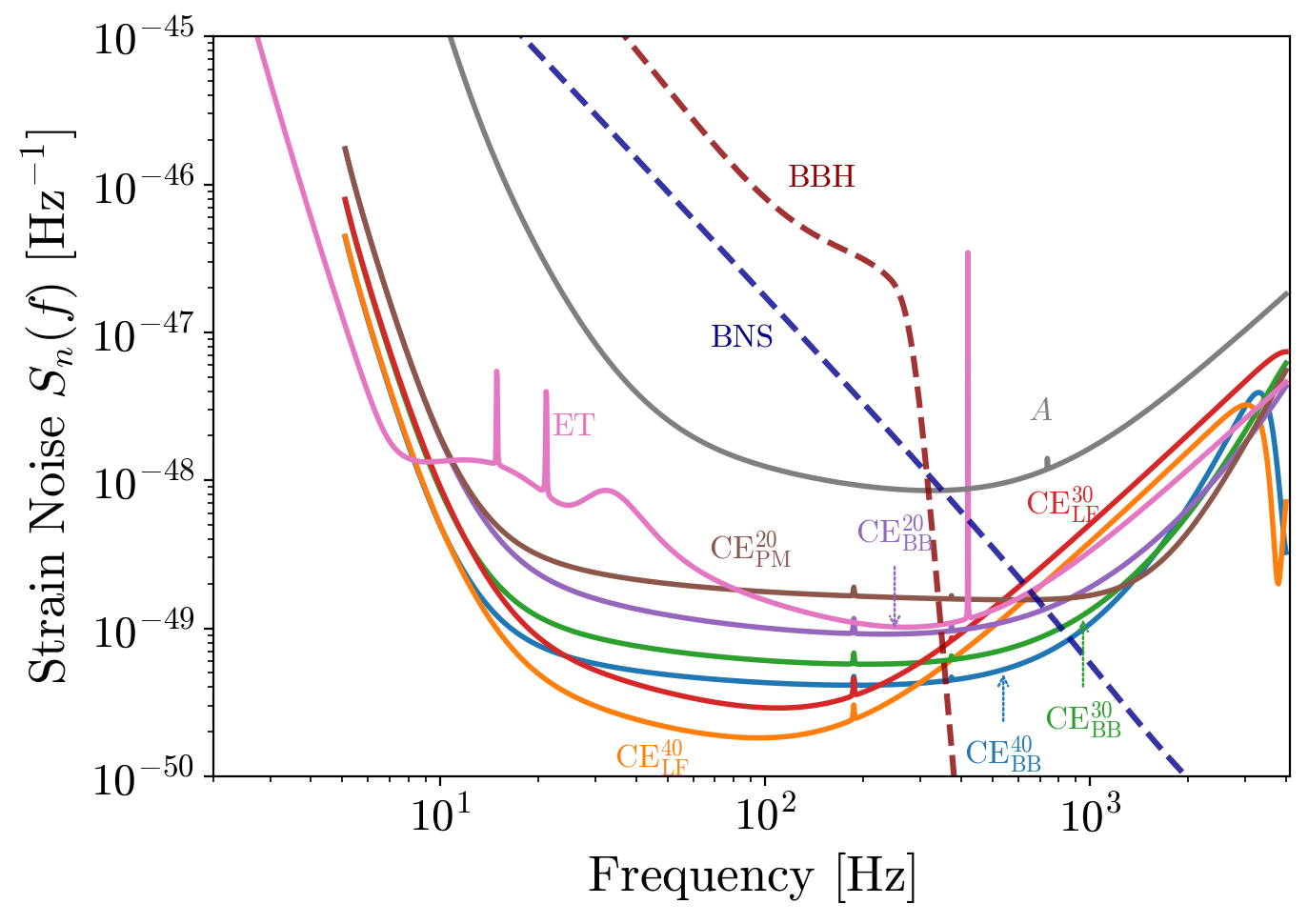}
    \caption{Power spectral densities (PSDs) of the individual detector configurations considered in this study: CE at 40 km in broadband ($\text{CE}^{40}_\text{BB}$) and low-frequency ($\text{CE}^{40}_\text{LF}$) tunings, at 30 km in broadband ($\text{CE}^{30}_\text{BB}$) and low-frequency ($\text{CE}^{30}_\text{LF}$) tunings, and at 20 km in broadband ($\text{CE}^{20}_\text{BB}$) and post-merger ($\text{CE}^{20}_\text{PM}$) tunings, alongside Einstein Telescope (ET) \cite{ET_TDS_14065} and LIGO-India at $A^\#$ (A) sensitivity \cite{LIGO_T2300041}. Dashed lines show the squared strain amplitude $|\tilde{h}(f)|^2$ of a representative BNS with component masses $1.4$--$1.4\,M_\odot$ at 100 Mpc (dark blue) and a BBH with component masses $35$--$30\,M_\odot$ at 500 Mpc (dark red), computed using the \texttt{IMRPhenomD} waveform model \cite{Khan:2015jqa}.}
    \label{fig:psds}
\end{figure}

\begin{table*}[t]
\centering
\caption{This table summarizes the static detector networks considered in this study. Networks with a total arm length of 80 km are highlighted in green, while networks with a total arm length of 60 km are highlighted in yellow and arm length of 40 highlighted in light green. Networks consisting of a single Cosmic Explorer (CE) detector combined with the Einstein Telescope (ET) and/or LIGO India are highlighted in orange. The baseline network is enclosed in a red box. The first column lists the network abbreviations, the second column describes the detector composition.}
\label{tab:ce_static_configs}
\newcommand{\colorrow}[3]{%
  \multicolumn{2}{@{}l@{}}{%
    \setlength{\fboxsep}{3pt}%
    \colorbox{#1}{%
      \parbox[c]{5.2cm}{\raggedright #2}\hspace{1em}\parbox[c]{10.2cm}{\raggedright #3}%
    }%
  }\\
}

\begin{tabular}{ll}
\hline
\textbf{Configuration} & \textbf{Detector composition} \\
\hline
\colorrow{lime!20}{$\text{CE}^{40}_\text{BB}$}{Single 40 km broadband detectors}
\colorrow{green!20}{$\text{CE}^{40}_\text{BB} + \text{CE}^{40}_\text{BB}$}{Two 40 km broadband detector}
\colorrow{green!20}{$\text{CE}^{40}_\text{LF} + \text{CE}^{40}_\text{LF}$}{Two 40 km low-frequency tuned detectors}
\colorrow{yellow!20}{$\text{CE}^{30}_\text{BB} + \text{CE}^{30}_\text{BB}$}{Two 30 km broadband detector}
\colorrow{yellow!20}{$\text{CE}^{30}_\text{LF} + \text{CE}^{30}_\text{LF}$}{Two 30 km low-frequency tuned detectors}
\colorrow{yellow!20}{\fcolorbox{red}{yellow!20}{$\text{CE}^{40}_\text{BB} + \text{CE}^{20}_\text{BB}$} (baseline network)}{One 40 km and one 20 km broadband detector}
\colorrow{yellow!20}{$\text{CE}^{40}_\text{BB} + \text{CE}^{20}_\text{PM}$}{40 km broadband + 20 km post-merger tuned detector}
\colorrow{yellow!20}{$\text{CE}^{40}_\text{LF} + \text{CE}^{20}_\text{BB}$}{40 km low-frequency tuned + 20 km broadband detector}
\colorrow{yellow!20}{$\text{CE}^{40}_\text{LF} + \text{CE}^{20}_\text{PM}$}{40 km low-frequency tuned + 20 km post-merger tuned detector}
\colorrow{orange!20}{$\text{CE}^{40}_\text{BB} + \text{ET}$}{40 km broadband detector + Einstein Telescope}
\colorrow{orange!20}{$\text{CE}^{40}_\text{BB} + A$}{40 km broadband detector + LIGO India in A\# sensitivity}
\colorrow{orange!20}{$\text{CE}^{40}_\text{BB} + \text{ET} + A$}{40 km broadband detector + Einstein Telescope + LIGO India in A\# sensitivity}
\colorrow{orange!20}{$\text{CE}^{40}_\text{BB} + \text{CE}^{20}_\text{BB} + \text{ET}$}{40 km broadband detector + Einstein Telescope + 20 km broadband detector}
\hline
\end{tabular}
\end{table*}

\section{Early Warning Triggered Dynamical Tuning}
\label{sec:tuning}

Different frequency tunings optimize sensitivity for different science goals, and no single static configuration can satisfy all of them simultaneously. In this section, we explore whether a detector can reduce or even remove this trade-off by dynamically switching between configurations in response to an incoming signal, rather than committing to one tuning for an entire observing run.

Figure~\ref{fig:psds} makes this trade-off concrete by showing the squared strain amplitude of representative BBH and BNS signals overlaid on the detector PSDs. For the BBH system shown, the merger occurs at a frequency below the crossover point at which the low-frequency and broadband PSDs have equal sensitivity, meaning that low-frequency tuning is the preferred configuration for this source class.  In contrast, the BNS signal merges above this crossover frequency, so a detector operating in low-frequency tuning loses sensitivity precisely at the late-inspiral frequencies above $\sim$300 Hz that are most important for tidal deformability measurements. This illustrates the fundamental tension: the optimal configuration for BBH detection differs from the optimal configuration for BNS tidal deformability, and no single frequency tuning can simultaneously maximize both.

Dynamic tuning \cite{Meers:1993sw, Simakov:2013uza} offers a potential way around this tension: instead of fixing the configuration for an entire run, the detector transitions between sensitivity configurations in response to an incoming signal. The key insight is that next-generation detectors will observe BNS inspirals lasting from minutes to hours before merger \cite{Chan:2018csa}, providing sufficient time to detect the signal in low-frequency tuning, estimate the source properties, and switch to broadband tuning before the signal reaches the tidal deformability sensitive frequency band. In this section, we first characterize how much early-warning time is available for dynamical tuning and then describe how the switching process can be approximated numerically.

\subsection{Early Warning}
\label{sec:early_waring}

The feasibility of dynamic tuning depends critically on how much time before merger a source can be confidently detected. If the available early warning time is too short, there may be insufficient time to trigger a configuration switch before the signal reaches the frequency band where the new tuning offers superior sensitivity. To assess whether dynamic tuning is practically viable across the BNS population, we therefore first characterize the distribution of available early-warning times for each detector network.

We quantify early-warning performance by computing the time before merger at which a given source accumulates sufficient SNR for a confident pre-merger detection. For early warning calculations, we calculate the time before merger at which the signal reaches an SNR of 10, a threshold commonly used in early-warning analyses to indicate a confident pre-merger detection with current and next-generation detectors \cite{Nitz:2020vym, Tohuvavohu:2024flg, Borhanian:2022czq}. Although early warning is also valuable for enabling electromagnetic follow-up, here we are only concerned with confidently detecting the source before merger, and we therefore do not compute sky localization. The BNS population used in this analysis was simulated for a five-year observing period following the star formation rate of \citet{Madau:2014bja} and a local merger rate of $50 \ Gpc^{-3} yr^{-1}$ \cite{Akyuz:2025ype, LIGOScientific:2025pvj} with signals modeled using the \texttt{TaylorF2} waveform approximant \cite{Messina:2019uby}.

\begin{figure*}[t]
    \centering
    \includegraphics[width=\textwidth]{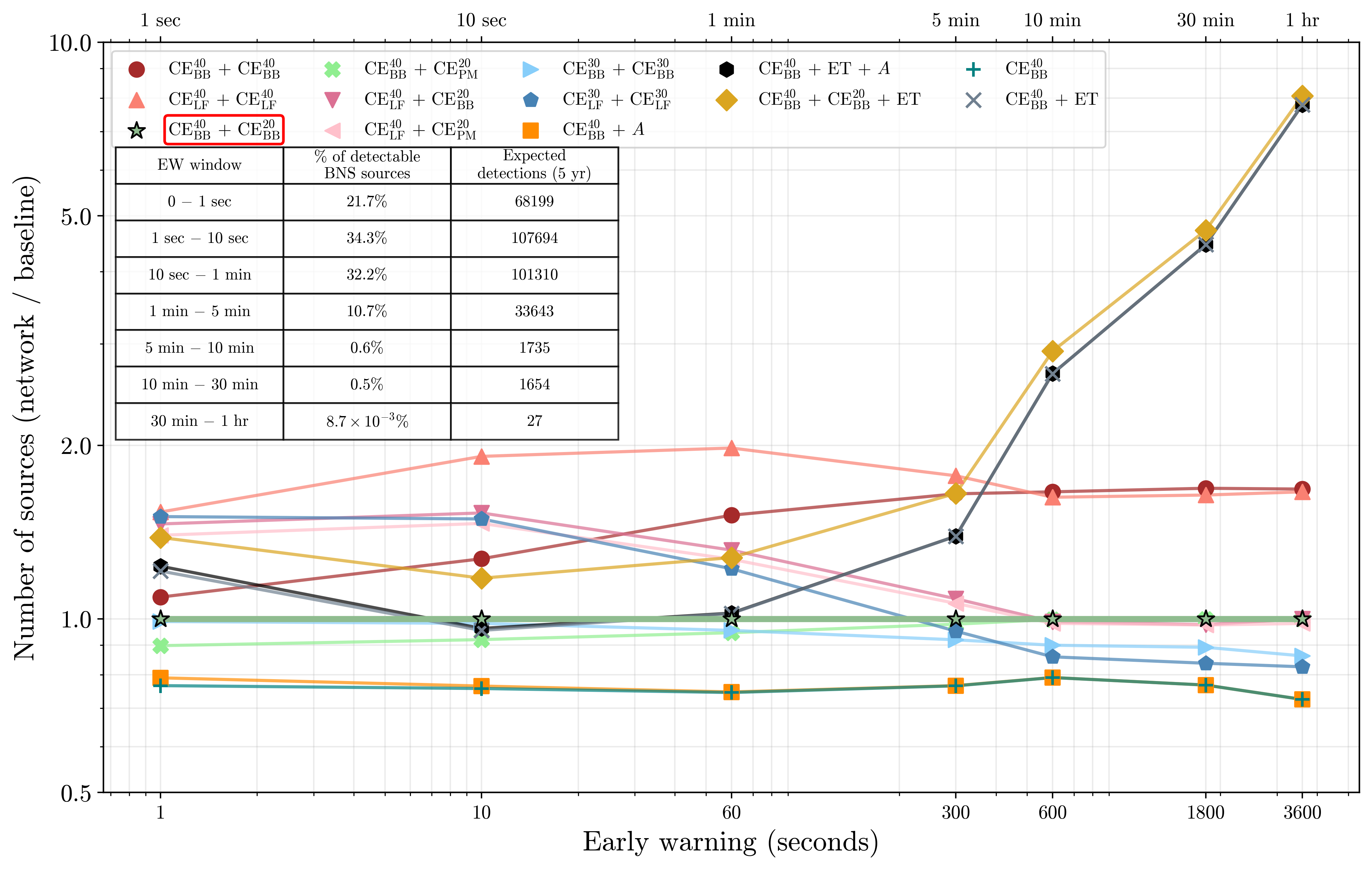}
    \caption{Early warning for BNS sources across different detector network configurations. Early warning is defined as the time before merger at which a source accumulates SNR = 10. The vertical axis shows the number of detections normalized to the baseline ($\text{CE}^{40}_\text{BB} + \text{CE}^{20}_\text{BB}$, marked with a red box in the legend), and the horizontal axis shows the available early-warning time; different markers and colors correspond to the network configurations listed in the legend. The inset table reports the fraction of the detectable BNS population and the expected number of detections over a five-year observing period within each early-warning time window for the baseline $\text{CE}^{40}_\text{BB} + \text{CE}^{20}_\text{BB}$ network. Low-frequency-tuned networks provide the largest early-warning gains at short timescales, while ET-incorporating networks dominate at longer timescales.}
    \label{fig:bns_ew}
\end{figure*}

As we can see from Figure~\ref{fig:bns_ew}, among networks consisting only of CE detectors, low-frequency-tuned configurations outperform their broadband counterparts at early-warning times up to approximately 5 minutes. Beyond this timescale, the performance of low-frequency and broadband configurations converges, with no significant difference observed at longer warning times. 

Among networks with a total CE arm length of 60 km, the 40+20 km configuration consistently outperforms the double 30 km configuration across all early-warning timescales. In particular, $\text{CE}^{30}_\text{LF} + \text{CE}^{30}_\text{LF}$ performs worse than the baseline $\text{CE}^{40}_\text{BB} + \text{CE}^{20}_\text{BB}$ at warning times beyond a few minutes, while $\text{CE}^{40}_\text{LF} + \text{CE}^{20}_\text{BB}$ maintains a performance advantage of up to $\sim1.5 \times$ over the baseline for warning times below 5 minutes. This supports the 40+20 km design as the preferred choice for a 60 km total arm length network.

The inclusion of A in $A^\#$ sensitivity has a negligible effect on early-warning detection rates, as evidenced by the near-complete overlap between the $\text{CE}^{40}_\text{BB}$and $\text{CE}^{40}_\text{BB} + A $ curves across all early-warning timescales. This is expected given A's significantly lower sensitivity at low frequencies compared to third-generation detectors. While A does not increase the number of early-warning detections, its contribution to the global network improves sky localization precision \cite{Gupta:2023lga}, which is valuable for electromagnetic follow-up campaigns.

Among all configurations considered, networks incorporating ET achieve the highest early-warning performance at timescales exceeding $\sim$5~minutes before merger. At an early-warning time of 1~hour, $\text{CE}^{40}_\text{BB} + \text{ET}$ and $\text{CE}^{40}_\text{BB} + \text{CE}^{20}_\text{BB} + \text{ET}$ detect $\sim 7.7\times$ and $\sim 8\times$ more sources than the baseline, respectively. Because the two curves nearly coincide, almost all of this gain comes from ET rather than the 20~km detector: ET's superior low-frequency sensitivity lets it detect BNS inspirals at earlier stages of their frequency evolution.

The early-warning times above are population averages, but the sources that matter the most for constraining the neutron star EOS are the loudest ones. These events also have the longest warning times: for the 100 loudest BNS sources used in our parameter estimation in section \ref{sec:tidal_def}, the early-warning time exceeds 10 minutes for every network configuration considered. We therefore take 10 minutes as the time available to complete a configuration switch. This is much longer than the slowest switch duration we test (100 s), so the transition can finish well before the signal reaches the tidal-deformability-sensitive band if necessary. Because these loudest sources will dominate the EOS constraints, they are the events we need for determining the EOS in any case, and they are exactly the ones for which dynamical tuning is guaranteed to be feasible.

\subsection{Dynamical Tuning}

The early-warning results show that a meaningful fraction of BNS sources are detected with enough lead time to allow a configuration change before merger. We use this timing to construct dynamical tuning explicitly: rather than fixing a single frequency configuration for an entire observing run, the detector begins in a low-frequency-tuned state, then switches to a broadband configuration once the source is confidently identified, recovering the high-frequency sensitivity needed for tidal deformability measurements near merger.

The performance metrics considered in this study require the detector PSD as input. We therefore construct effective PSDs corresponding to dynamical tuning, assuming that the detector noise remains stationary within each configuration.

\begin{figure}[t]
    \centering
    \includegraphics[width=\columnwidth]{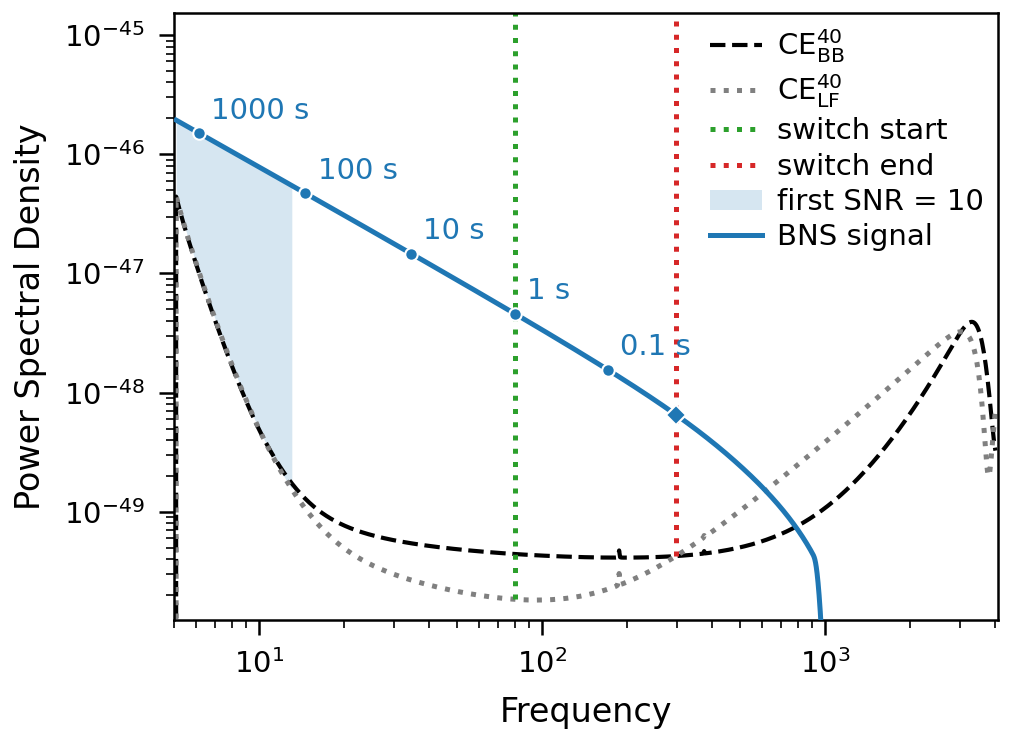}
    \caption{Effective PSD for dynamical tuning, shown for a 1\,s switch that ends at the equal-sensitivity point. The BNS signal (solid blue) is $4f|\tilde{h}(f)|^2$ for a face-on binary neutron star with source-frame masses $1.4+1.4\,M_\odot$ at $z\simeq1.21$, ($d_L\simeq8.6$\,Gpc), modeled with IMRPhenomD\_NRTidalv2 \cite{Dietrich:2019kaq} ($\Lambda_1=\Lambda_2=400$); its ratio to a noise curve is the integrand of the squared SNR per logarithmic frequency interval. The detector starts in the low-frequency configuration ($\text{CE}^{40}_\text{LF}$, dotted gray), where the source accumulates an SNR of 10 and is confidently identified by 13.1\,Hz (shaded), about 133\,s before the signal reaches the equal-sensitivity point with the broadband configuration ($\text{CE}^{40}_\text{BB}$, dashed black) at 297.5\,Hz (diamond). Circles mark the time remaining before this point, mapped to frequency with the stationary phase approximation; the 10\,s and 100\,s circles show where longer switches would begin. The vertical dotted lines bound the 1\,s switch, which spans 80.2--297.5\,Hz: the effective PSD follows $\text{CE}^{40}_\text{LF}$ below the green line, is set to a large constant value between the lines so that this band contributes negligibly to the SNR, and follows $\text{CE}^{40}_\text{BB}$ above the red line. The SNR assumes an optimally oriented source in a single detector.}
    \label{fig:dynamic_psd}
\end{figure}

The detector initially operates in the low-frequency-tuned state ($\text{CE}^{40}_\text{LF}$, dotted curve in Figure \ref{fig:dynamic_psd}). Once the accumulated matched-filter SNR exceeds 10 and the source is confidently identified, the source parameters, in particular the chirp mass, are used to predict the merger frequency. If this predicted merger frequency lies above the frequency at which the low-frequency and broadband PSDs have equal sensitivity, the detector is triggered to switch to the broadband configuration (CE40, dashed curve in Figure \ref{fig:dynamic_psd}). Otherwise, the detector remains in the low-frequency state for the duration of the observation.

Since PSDs are frequency-domain constructs while the switch is a time-domain process, we map between the two using the stationary phase approximation \cite{Droz:1999qx}, which establishes a unique correspondence between the instantaneous gravitational-wave frequency and the time remaining before coalescence for a given source; the circles in Figure \ref{fig:dynamic_psd} shows this mapping for a representative BNS. Because this mapping depends on source-specific parameters such as the chirp mass and time of coalescence, the resulting effective PSD varies across different signals, even for identical switch parameters.

The switch is characterized by two parameters: the \textit{switch time}, defined as how many seconds before the equal-sensitivity point the transition begins, and the \textit{switch duration}, defined as the time required to complete the transition. Figure~\ref{fig:dynamic_psd} illustrates a 1 s switch that ends as the signal reaches the equal-sensitivity point at 297.5 Hz. Because the signal sweeps rapidly through frequency near merger, even this 1 s window spans 80.2–297.5 Hz. When the switch begins earlier, the window falls at lower frequencies where the signal evolves more slowly, so a window of the same duration spans a narrower frequency band, reducing the signal power lost during the transition. The cost is that the detector then operates in the broadband configuration below the equal-sensitivity point, where the low-frequency configuration is more sensitive. Longer switch durations extend the period of degraded sensitivity toward lower frequencies (the circles in Figure~\ref{fig:dynamic_psd} mark where a 10 s or 100 s switch would begin for this source), where a progressively larger fraction of the total accumulated signal power resides, resulting in greater SNR loss.

During the transition between configurations, we conservatively assume that effectively all sensitivity is lost, setting the effective PSD to a large constant value within the switch window, so that this band contributes negligibly to the SNR. In practice, the signal recycling mirror transmissivity can vary continuously during the reconfiguration \cite{deVine:2002cn}, meaning that some fraction of the signal power may still be recoverable. Our assumption therefore represents a conservative lower bound on the performance of dynamical tuning. To account for technological uncertainty in the transition speed, we consider switch durations of 0, 0.1, 1, 10, and 100 seconds, and switch times of 0, 0.5, 1, and 5 seconds before the equal-sensitivity point.

The dynamical networks considered are listed in Table~\ref{tab:ce_dynamic_configs}. We analyze two primary dynamical configurations involving transitions between CE designs: a transition from the 40 km low-frequency configuration to the broadband configuration, and a similar transition for the 30 km design. A transition from the 20 km broadband configuration to the 20 km post-merger–tuned (PM) configuration is omitted because, with the most recent PSD updates, the sensitivity advantage at kilohertz frequencies is negligibly small, as discussed in Sec.~\ref{sec:BNS_pm}.

\begin{table*}[t]
\centering
\caption{This table summarizes the dynamic detector networks considered in this study. Networks with a total arm length of 80 km are highlighted in green, while networks with a total arm length of 60 km are highlighted in yellow and arm length of 40 highlighted in light green. Networks consisting of a single Cosmic Explorer (CE) detector combined with the Einstein Telescope (ET) and/or LIGO India are highlighted in orange. The first column lists the network abbreviations, the second column describes the detector composition.}
\label{tab:ce_dynamic_configs}
\newcommand{\colorrow}[3]{%
  \multicolumn{2}{@{}l@{}}{%
    \setlength{\fboxsep}{3pt}%
    \colorbox{#1}{%
      \parbox[c]{5.2cm}{\raggedright #2}\hspace{1em}\parbox[c]{10.2cm}{\raggedright #3}%
    }%
  }\\
}

\begin{tabular}{ll}
\hline
\textbf{Configuration} & \textbf{Detector composition} \\
\hline
\colorrow{lime!20}{$\text{CE}^{40}_{\text{LF} \to \text{BB}}$}{Single dynamic 40 km detector that can switch to low frequency configuration to broadband configuration}
\colorrow{green!20}{$\text{CE}^{40}_{\text{LF} \to \text{BB}} + \text{CE}^{40}_{\text{LF} \to \text{BB}}$}{Two dynamic 40 km detectors that can switch to low frequency configuration to broadband configuration}
\colorrow{yellow!20}{$\text{CE}^{30}_{\text{LF} \to \text{BB}} + \text{CE}^{30}_{\text{LF} \to \text{BB}}$}{Two dynamic 30 km detectors that can switch to low frequency configuration to broadband configuration}
\colorrow{yellow!20}{$\text{CE}^{40}_{\text{LF} \to \text{BB}} + \text{CE}^{20}_{\text{BB}}$}{One dynamic 40 km detector that can switch to low frequency configuration to broadband configuration + 20 km broadband detector}
\colorrow{yellow!20}{$\text{CE}^{40}_{\text{LF} \to \text{BB}} + \text{CE}^{20}_{\text{PM}}$}{One dynamic 40 km detector that can switch to low frequency configuration to broadband configuration + 20 km post-merger tuned detector}
\colorrow{orange!20}{$\text{CE}^{40}_{\text{LF} \to \text{BB}} + \text{ET}$}{One dynamic 40 km detector that can switch to low frequency configuration to broadband configuration + Einstein Telescope}
\colorrow{orange!20}{$\text{CE}^{40}_{\text{LF} \to \text{BB}}$, A}{One dynamic 40 km detector that can switch to low frequency configuration to broadband configuration + LIGO India in A\# sensitivity}
\colorrow{orange!20}{$\text{CE}^{40}_{\text{LF} \to \text{BB}}$, ET, A}{One dynamic 40 km detector that can switch to low frequency configuration to broadband configuration + Einstein Telescope + LIGO India in A\# sensitivity}
\colorrow{orange!20}{$\text{CE}^{40}_{\text{LF} \to \text{BB}}$, $\text{CE}^{20}_{\text{BB}}$, ET}{One dynamic 40 km detector that can switch to low frequency configuration to broadband configuration + 20 km broadband detector + LIGO India}
\hline
\end{tabular}
\end{table*}

\subsection{Technical feasibility of dynamical tuning}

In the tunable CE design, the broadband and low-frequency tunings share the same arm cavities and SEC length and differ only in the SEM transmissivity with no microscopic detuning of the SEC \cite{Srivastava:2022slt}. Our switch is therefore a single change of SEC bandwidth per qualified event, not the continuous chirp tracking \cite{Simakov:2013uza, Meers:1993sw}. The CE design allows this change to be made between observing runs by replacing the SEM \cite{Srivastava:2022slt}; doing it within an event requires a variable-reflectivity SEM, such as a compound Fabry–Perot or Michelson mirror \cite{deVine:2002cn}. A benchtop Michelson-based version has demonstrated dynamic, independent control of bandwidth and peak frequency \cite{deVine:2002cn}.

Open challenges include maintaining lock, since changing the signal-mirror reflectivity alters the control signals of other degrees of freedom \cite{Malec:2006hpa}. The squeezer’s filter cavity must be retuned \cite{Srivastava:2022slt}, and any loss the compound mirror adds must stay low, because SEC loss limits the broadband tuning \cite{Srivastava:2022slt}. Transients and calibration during the switch also need modeling. Our assumptions relax these requirements. Because sensitivity is set to zero during the switch, any data lost in the transition is already accounted for, and even a 100 s switch recovers near-broadband tidal constraints for the loudest sources, which have more than 10 minutes of warning. Dynamical tuning thus requires a bandwidth change completed within $\sim 100$ s and triggered $\sim 10$ minutes before merger, which remains to be demonstrated at CE scale.

\section{Parameter Measurability Across Frequency Bands}
\label{sec:mesa}
To investigate how different frequency regions contribute to constraining mass ratio ($\eta$), chirp mass ($\mathcal{M}$), and effective tidal deformability ($\tilde\Lambda$) we compute the measurability integrals defined by \citet{Damour:2012yf}. These integrals arise naturally within the Fisher information matrix formalism as frequency-weighted contributions to the signal, and take the form:

\begin{equation}
I_{p} = \int d\ln(f) f \gamma(f) v(f)^p \propto \int d\ln(f) f \frac{f^{-7/3}}{S_n(f)} f^{p/3},
\label{equation:mesaur}
\end{equation}

where $v(f)$ is the post-Newtonian (PN) \cite{Blanchet:2013haa} velocity. The power $p$ determines whether the measurability is dominated by low-frequency or high-frequency contributions; specifically p = -10 for $\mathcal{M}$, p = -6 for $\eta$ and p = 10 for $\tilde\Lambda$ \cite{Damour:2012yf}.

\begin{figure}[h!]
    \centering
    \includegraphics[width=\textwidth,height=0.7\textheight,keepaspectratio]{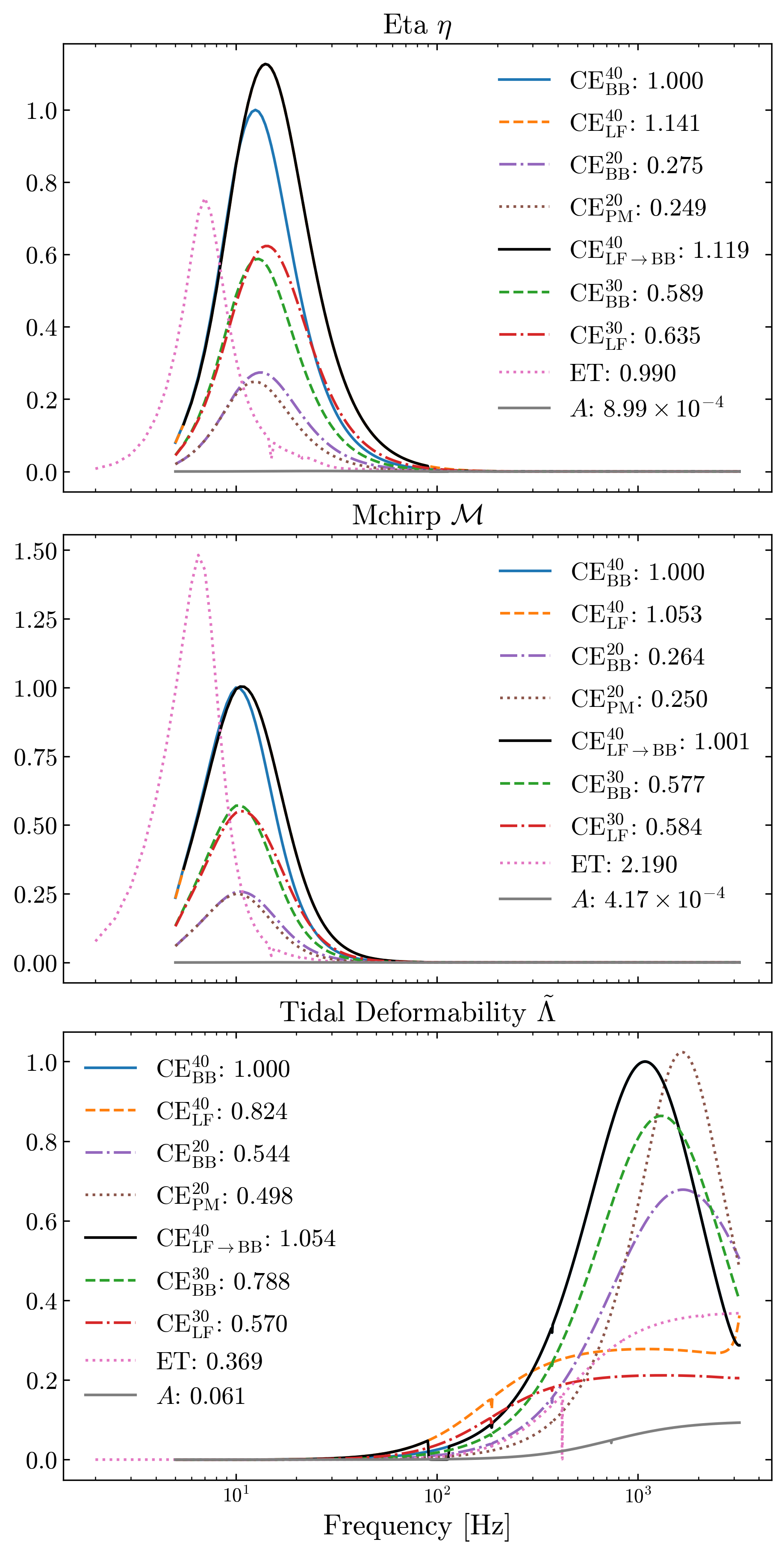}
    \caption{Measurability integrands of $\eta$ (top), $\mathcal{M}$ (middle), and effective tidal deformability (bottom) for different detector PSDs. The legends list the detector names along with the corresponding integral values. The dynamical PSD is computed using a binary neutron star system with a primary mass of $1.7,M_\odot$ and a secondary mass of $1.4,M_\odot$, with switching time $=1$ s and switch duration $=1$ s. Both the integrands and the integral values are normalized to $\text{CE}^{40}_\text{BB}$for easier comparison.}
    \label{fig:mesa}
\end{figure}

Figure \ref{fig:mesa} shows these integrands normalized to the peak of the $\text{CE}^{40}_\text{BB}$sensitivity. As expected, the measurement of $\eta$ and $\mathcal{M}$ is higher at lower frequencies, corresponding to the early inspiral stages. In this regime, $\text{CE}^{40}_\text{LF}$is the most sensitive configuration. Conversely, the measurement of $\tilde\Lambda$ peaks at higher frequencies, corresponding to the late inspiral and merger. $\text{CE}^{40}_\text{BB}$exhibits the best performance here, consistent with its superior high-frequency sensitivity.

In addition to the static detector configurations, Figure \ref{fig:mesa} includes a dynamic PSD, in which the detector switches from $\text{CE}^{40}_\text{LF}$ to $\text{CE}^{40}_\text{BB}$ with a switch time of 1s before the equal-sensitivity point and a switch duration of 1 s, for a BNS signal with a primary mass of $1.7 \, M_\odot$ and a secondary mass of $1.4 \,M_\odot$. The resulting integral values show that this dynamic configuration performs nearly as well as $\text{CE}^{40}_\text{LF}$ for $\eta$ and $\mathcal{M}$, while matching the performance of $\text{CE}^{40}_\text{BB}$for $\tilde\Lambda$. This demonstrates that dynamic switching may enable the simultaneous measurement of parameters that are sensitive to disparate frequency ranges.

\section{The choice of metrics}

To evaluate the performance of different detector networks and tunings, we focus on a representative set of metrics that capture sensitivity across different regions of the frequency domain, rather than exhaustively covering every metric relevant to next-generation detectors. For BNS sources, we use the measurement of tidal deformability and the post-merger signal. To investigate Population III BHs, we use ability to constrain distance as our representative metric for BBH signals \citep{Ng:2020qpk}.

\subsection{Population III Black Holes}
\label{sec:popIII}

Population III black holes (Pop III BHs) are remnants of the first generation of stars in the universe \cite{Klessen:2023qmc}. These black holes are expected to predominantly form around redshift $z \sim 11.5$ \cite{Ng:2020qpk}, making them accessible to third-generation gravitational wave observatories \cite{Ng:2020qpk}.

Population III stars are characterized by their extremely low metallicity \cite{Krticka:2005db}, which leads to weak stellar winds \cite{Krticka:2003sv}. As a result, they are expected to reach masses exceeding $100\,M_\odot$ \cite{Bromm:2001bi, Abel:2001pr}. Understanding their mass distribution is important because stars in the range of $60\text{--}230\,M_\odot$ are predicted to undergo pair-instability supernovae \cite{Belczynski:2016jno}, resulting in complete disruption and leaving no remnant behind \cite{Evans:2021gyd}. Consequently, the mass distribution of Pop III BHs is expected to span from tens to hundreds of solar masses, with a mass gap between $\sim 60$ and $\sim 150\,M_\odot$ \cite{LIGOScientific:2020ufj, Belczynski:2016jno}. 

To date, there have been no detections of Pop III BHs \cite{Evans:2021gyd}, and current and future X-ray telescopes, as well as the space-based gravitational-wave observatory LISA \cite{LISA:2022yao, LISA:2017pwj, LISA:2024hlh}, are not sensitive to the regime where the population of these systems is expected to be detected \cite{Evans:2021gyd, LISACosmologyWorkingGroup:2022jok}. Therefore, CE will be essential for detecting Pop III BHs and to understand the mass gap caused by pair-instability supernovae, as well as the properties of their progenitors \cite{Evans:2021gyd}.

Although parameters such as mass, redshift, and spin can be used to probe Pop III populations, these properties remain poorly constrained \cite{Klessen:2023qmc}. However, as demonstrated in \citet{Ng:2020qpk}, redshift measurements alone may be sufficient to statistically distinguish Pop III BHs from younger stellar populations when using third generation detectors. Motivated by this result, we now examine how well the distance to these sources can be constrained.

\subsubsection{Detection Efficiency of Distant Binary Black Hole Mergers}
\label{sec:det_eff}

\begin{figure}[h!]
    \centering
    \includegraphics[width=\columnwidth]{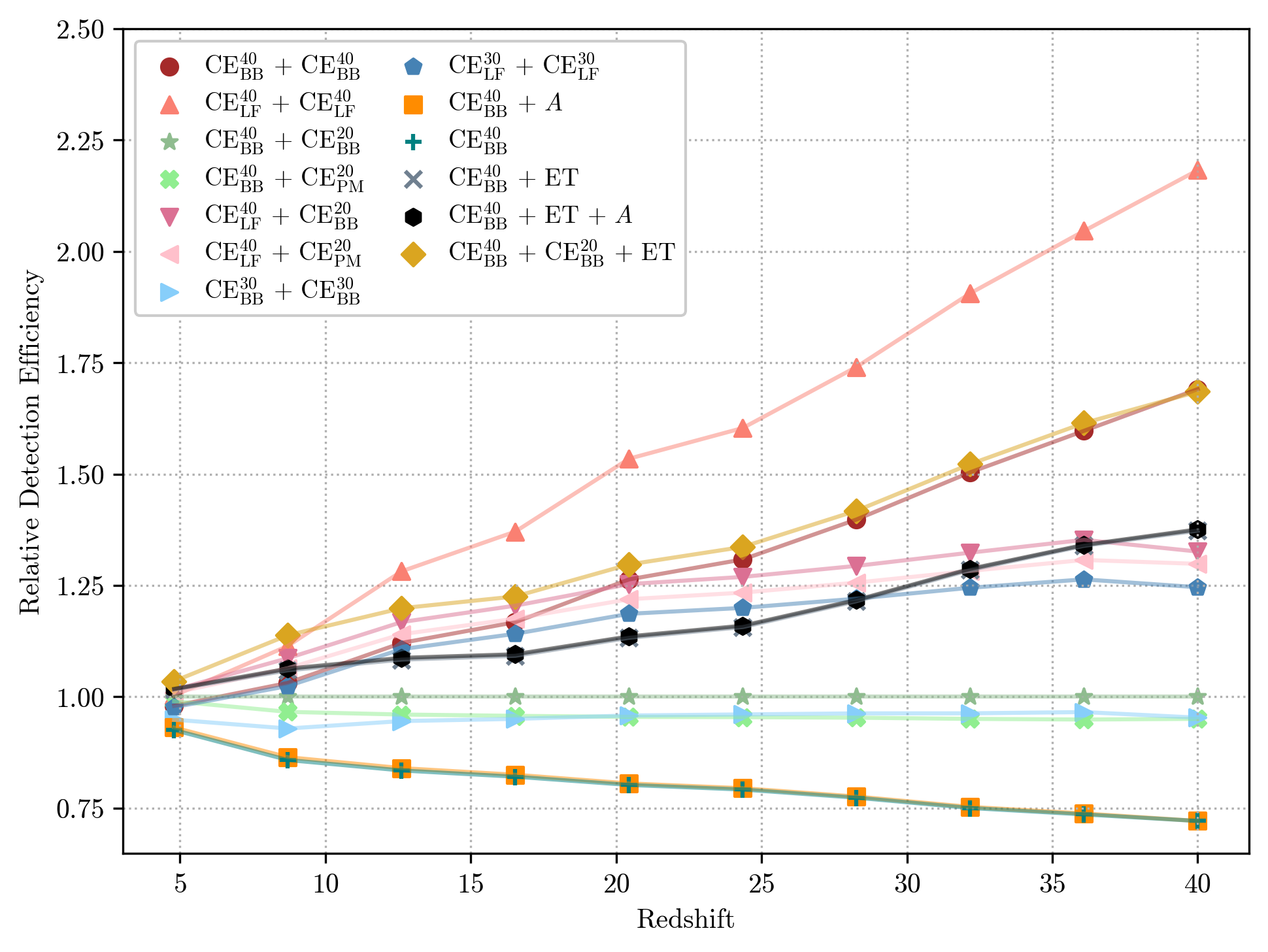}
    \caption{Relative detection efficiency for BBH sources as a function of redshift. The efficiency is defined as the ratio of detected sources to the total number of injected sources, normalized to the baseline $\text{CE}^{40}_\text{BB} + \text{CE}^{20}_\text{BB}$ network. A detection is counted when the network SNR exceeds 10. Different markers correspond to different detector network configurations. }
    
    \label{fig:bbh_det_eff}
\end{figure}

To evaluate the detection performance of different network configurations, we compute the relative detection efficiency, defined as the fraction of injected sources with a network SNR exceeding 10, normalized to the same fraction for the baseline $\text{CE}^{40}_\text{BB} + \text{CE}^{20}_\text{BB}$ network. Because this quantity is a ratio of detected fractions for two networks evaluated on the same injections, it is independent of the assumed merger rate, which sets only the overall normalization of the population. It does, however, depend on the shape of the population, in particular the source-frame mass distribution. The BBH population is simulated over a five-year observation period using the \texttt{IMRPhenomXPHM} waveform model \cite{Pratten:2020ceb}. Source-frame primary masses and mass ratios are drawn from the median population predictive distributions of the model inferred from GWTC-3 \cite{KAGRA:2021duu}, which places most primaries between $\sim 7$ and $\sim 35\,M_\odot$, with fewer than 1\% above $50\,M_\odot$. Spin magnitudes are drawn from the corresponding GWTC-3 spin-magnitude distribution, with isotropic spin orientations. Source redshifts follow the star formation rate of \citet{Madau:2014bja}.

Because BBH inspiral and merger signals primarily occur at relatively low frequencies ($25<f < 250$ Hz for GW150914 like signals \cite{LIGOScientific:2016aoc}), configurations optimized for low-frequency sensitivity are expected to yield higher SNRs. This advantage becomes more pronounced for high-redshift sources; as the universe expands, the gravitational-wave signal is redshifted to lower observed frequencies. Consequently, detectors with enhanced low-frequency performance can track the inspiral for a longer duration.

 Figure~\ref{fig:bbh_det_eff}, confirms this expectation across every arm-length class considered. Low-frequency-tuned networks ($\text{CE}^{40}_\text{LF} + \text{CE}^{40}_\text{LF}$, $\text{CE}^{30}_\text{LF} + \text{CE}^{30}_\text{LF}$, and the mixed $\text{CE}^{40}_\text{LF} + \text{CE}^{20}_\text{BB}$) consistently outperform their broadband counterparts, with the advantage widening toward high redshift. $\text{CE}^{40}_\text{LF} + \text{CE}^{40}_\text{LF}$ is the strongest network overall, reaching roughly 30\% higher efficiency than $\text{CE}^{40}_\text{BB} + \text{CE}^{40}_\text{BB}$ at the highest redshifts probed. Among the shorter-baseline networks, $\text{CE}^{40}_\text{LF} + \text{CE}^{20}_\text{BB}$ performs best, closely followed by $\text{CE}^{30}_\text{LF} + \text{CE}^{30}_\text{LF}$.

Two design choices, by contrast, have little affect on this science case. Post-merger tuning of the 20 km detector provides no measurable benefit: $\text{CE}^{40}_\text{BB} + \text{CE}^{20}_\text{BB}$ and $\text{CE}^{40}_\text{BB} + \text{CE}^{20}_\text{PM}$ track each other almost exactly, as do $\text{CE}^{40}_\text{LF} + \text{CE}^{20}_\text{BB}$ and $\text{CE}^{40}_\text{LF} + \text{CE}^{20}_\text{PM}$, indicating that the $\text{CE}^{20}_\text{BB}$/$\text{CE}^{20}_\text{PM}$ sensitivity difference does not affect total network SNR for these sources. LIGO-India's inclusion is similarly doesn't have a significant affect, since its low-frequency sensitivity falls well short of the third-generation detectors. Adding ET to the baseline, however, lifts $\text{CE}^{40}_\text{BB} + \text{CE}^{20}_\text{BB}$'s performance to a level comparable to the double-detector $\text{CE}^{40}_\text{BB} + \text{CE}^{40}_\text{BB}$ network, effectively substituting for a second low-frequency-sensitive 40 km arm.

Taken together, these results identify low-frequency sensitivity as the key design lever for detecting high-redshift BBH mergers, the regime most relevant to Population III black holes.

\subsubsection{Bayesian Framework for Distance Estimation}
\label{sec:distance}

\begin{figure*}[p]
    \centering
    \includegraphics[width=\textwidth,height=0.88\textheight,keepaspectratio]{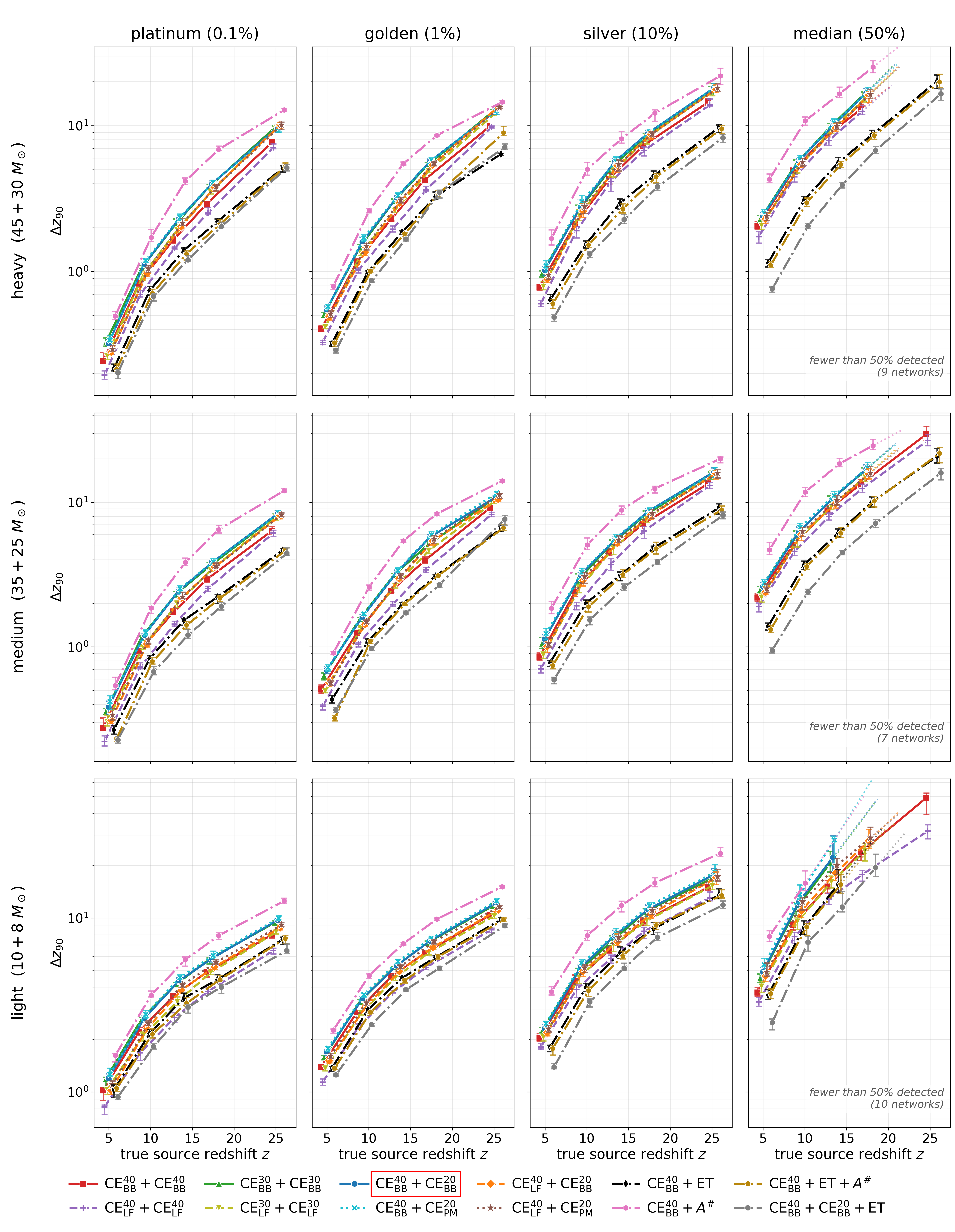}
    \caption{Redshift measurement precision for the twelve static detector networks.
$\Delta z_{90} \equiv P_{95}(z) - P_{5}(z)$ is the width of the 90\% credible interval
in redshift, obtained by converting each luminosity-distance posterior with Planck15
cosmology; smaller is better. Rows are the $45+30$ (top), $35+25$ (middle) and
$10+8\,M_\odot$ (bottom) populations. Columns are percentile tiers: within each
redshift bin the $\Delta z_{90}$ values are sorted ascending and the tier reports the
$\lfloor N p \rceil$-th entry, with $p = 0.1\%$ (\emph{platinum}), $1\%$
(\emph{golden}), $10\%$ (\emph{silver}) and $50\%$ (\emph{median}). Sources are placed
at $D_L = 50$, $100$, $150$, $200$ and $300$\,Gpc, i.e.\ $z = 5.20$, $9.49$, $13.59$,
$17.60$ and $25.43$; markers are offset horizontally within each bin for legibility.
Error bars are bootstrap intervals on the order statistic and include the
source-population scatter common to all networks. Platinum and golden use
$N = 10{,}400$ sources per bin, silver and median $N = 400$. A tier is left blank
where fewer than $Np$ sources are detected (not where there are no detections); in
the median column the annotation gives the number of networks affected. The baseline
$\text{CE}^{40}_\text{BB}+\text{CE}^{20}_\text{BB}$ is boxed in red in the legend.}
    \label{fig:bbh_pe_abs}
\end{figure*}

\begin{figure*}[p]
    \centering
    \includegraphics[width=\textwidth,height=0.96\textheight,keepaspectratio]{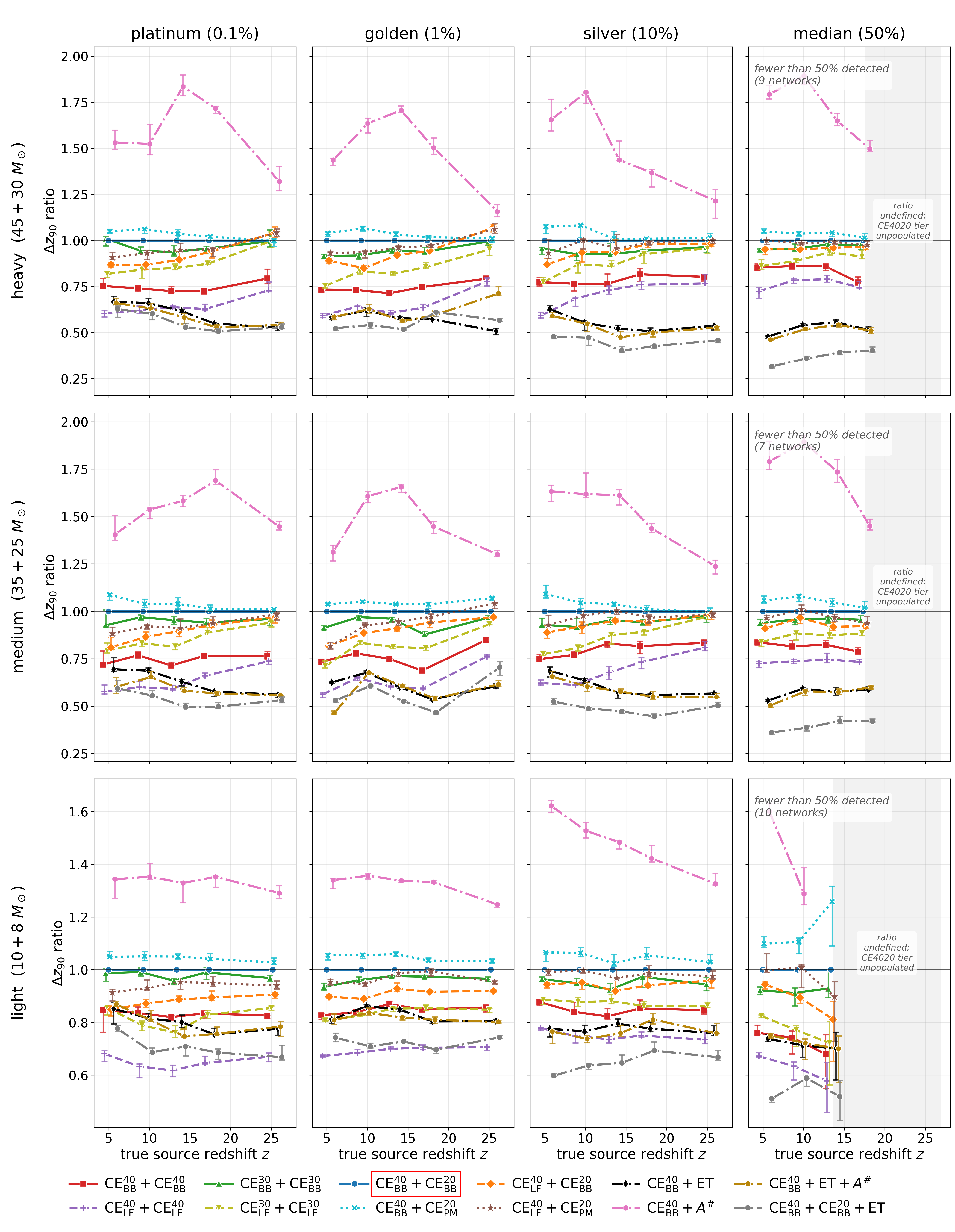}
    \caption{Redshift measurement precision relative to the baseline network, for the
same configurations, populations and tiers as Fig.~\ref{fig:bbh_pe_abs}. Each curve
gives $\Delta z_{90} / \Delta z_{90}^{\,\text{base}}$ on a linear axis, where the
baseline $\text{CE}^{40}_\text{BB}+\text{CE}^{20}_\text{BB}$ (boxed in red in the
legend) is the horizontal line at unity. Shaded regions in the median column mark
redshifts at which the baseline itself has too few detections to define the 50th
percentile, so the ratio is undefined; curves are not extended into them. Error bars
are computed by bootstrap directly on the ratio, not propagated from
Fig.~\ref{fig:bbh_pe_abs}. Redshift bins, marker offsets, blank-tier convention and
source counts are as in Fig.~\ref{fig:bbh_pe_abs}.}
    \label{fig:bbh_pe_ratio}
\end{figure*}

In a separate analysis, we estimate the redshift of the sources using parameter estimation (PE) techniques implemented in the PyCBC Inference \cite{Biwer:2018osg}. These methods compute posterior distributions for the source parameters using Bayesian inference. For this study, we employed the \texttt{IMRPhenomXPHM} waveform model \cite{Pratten:2020ceb} and utilized the nested sampler dynesty \cite{Speagle:2019ivv}.

The sources were simulated with three different sets of fixed source-frame masses. The heavy sources have primary and secondary masses of 45 $M_\odot$ and 30 $M_\odot$, respectively. The medium sources have primary and secondary masses of 35 $M_\odot$ and 25 $M_\odot$, respectively. The light sources have primary and secondary masses of 10 $M_\odot$ and 8 $M_\odot$, respectively and the distance bins are at redshift 5.2, 9.5, 13.6, 17.6, 25.4. Parameters other than distance were sampled from astrophysically motivated probability distributions. The sources were then placed at different distances while keeping all other parameters fixed.

We performed a full Bayesian analysis on these sources using different numbers of live points. First, we performed runs with 100 live points using broad, safe priors. We then repeated these runs with narrower priors derived from the initial run and increased the number of live points until convergence was achieved. We applied two tests for convergence. The first is a KS test, where we compare the posterior distributions from runs with different numbers of live points; if the $p$-value is larger than 0.05, the test is considered satisfied. The second test compares the SNR recovered in the PE run with the injection SNR, requiring
\begin{equation}
  \left|\rho_{\rm inj}^{2}-\rho_{\rm est}^{2}\right|^{1/2} < 2\,\rho_{\rm inj}^{1/2},
\end{equation}
where $\rho_{\rm inj}$ is the injection SNR and $\rho_{\rm est}$ is the SNR estimated from the PE run. We continue increasing the number of live points until both conditions are satisfied.

For every simulated source, the luminosity-distance posterior is converted to a redshift posterior, and we record the 90\% credible width. 

Within each redshift bin, sources are ranked by $\Delta z_{90}$ and we report four fixed percentiles of that ranking: the best-measured 0.1\% (``platinum''), 1\% (``golden''), 10\% (``silver'') and 50\% (``median'') of the population. A tier is undefined in any bin where fewer sources are detected than its rank requires. The platinum and golden tiers use $N=10400$ simulated sources per network and bin, i.e.\ about 10 platinum and 104 golden sources. The silver and median tiers use $N=400$, i.e.\ 40 and 200 sources. To compare networks, we show the ratio to the $\text{CE}^{40}_\text{BB} + \text{CE}^{20}_\text{BB}$ baseline (Fig.~\ref{fig:bbh_pe_ratio}); a ratio below one means a tighter redshift measurement than the baseline.

The Pop III merger rate is highly uncertain: predictions vary by more than an order of magnitude depending on the assumed initial mass function, binary fraction, and star-formation history of the first stars \cite{Santoliquido:2023wzn, Kinugawa:2014zha}. Our conclusions about detector networks should not inherit this uncertainty, so we report a metric that separates detector performance from the astrophysical population. The quantity we report, $\Delta z_{90}$ at a fixed percentile and its ratio to the baseline, depends only on the network sensitivity and on the source properties within each bin, not on the assumed merger rate. The fixed source-frame masses serve the same purpose for the mass distribution, which is also poorly constrained \cite{Klessen:2023qmc}. The rate only sets how many sources fall in each tier, and readers can rescale the counts for any rate model. For example, for the heavy population ($45+30\,M_\odot$) in the $9<z<10$ shell, a merger-rate density of $10\,{\rm Gpc^{-3}\,yr^{-1}}$ gives about 250 mergers per year. The golden tier (1\%) then contains about 2.5 sources per year (about 13 over five years), the platinum tier about 0.25 per year, the silver tier about 25 per year, and the median tier about 125 per year. A rate ten times lower reduces these counts by the same factor but leaves the $\Delta z_{90}$ ratios, and therefore the ranking of networks, unchanged.

Across all three mass populations, $\Delta z_{90}$ grows steadily with redshift (Fig.~\ref{fig:bbh_pe_abs}): for the baseline, the best-measured (platinum) heavy sources go from $\sim 0.3$ at $z \simeq 5$ to $\sim 10$ at $z \simeq 25$, and the ET-inclusive networks roughly halve this value at $z \simeq 25$. Networks that add ET give the tightest constraints in most panels of Fig.~\ref{fig:bbh_pe_ratio}: $CE^{40}_{\rm BB}+CE^{20}_{\rm BB}$+ET reaches ratios of $\sim 0.3$--$0.7$ for the heavy and medium populations and $\sim 0.5$--$0.8$ for the light population, while CE$^{40}_{\rm BB}$+ET reaches $\sim 0.45$--$0.7$ for the heavy and medium populations. The gain from ET is smaller for the light population, however, where $\mathrm{CE}^{40}_{\mathrm{BB}}$+ET reaches only $\sim 0.7$--$0.85$. Adding A to CE$^{40}_{\rm BB}$+ET has little effect in most panels, whereas replacing the 20 km detector with A ($CE^{40}_{\rm BB}$+A) gives the weakest constraints in every panel, with $\Delta z_{90}$ 1.2--2.5 times the baseline. Among CE-only networks, $CE^{40}_{\rm LF}+CE^{40}_{\rm LF}$ gives the tightest constraints (ratios $\sim 0.6$--$0.8$), and in the platinum and golden tiers of the light population it matches or outperforms even the ET-inclusive networks. Among the 60 km networks, CE$^{30}_{\rm LF}$+CE$^{30}_{\rm LF}$ improves on the baseline by $\sim 10$--$25\%$ and CE$^{40}_{\rm LF}$+CE$^{20}_{\rm BB}$ by $\sim 5$--$15\%$, with both gains shrinking toward $z \simeq 25$ for the heavy and medium populations, where they largely vanish, while CE$^{30}_{\rm BB}$+CE$^{30}_{\rm BB}$ is slightly better than the baseline by up to $\sim 10\%$. CE$^{20}_{\rm PM}$ offers no improvement and is slightly worse than CE$^{20}_{\rm BB}$, consistent with its BBH detection efficiency in Sec.~\ref{sec:det_eff}. At the highest redshifts the median tier is undefined for most networks because fewer than 50\% of the sources are detected; for the baseline this occurs beyond $z \simeq 18$ for the heavy and medium populations and beyond $z \simeq 14$ for the light population. At $z \simeq 25$ only the ET-inclusive networks keep the heavy median tier defined, joined by the two double-40 km networks for the medium population, while for the light population only the double-40 km networks do. Together with the detection-efficiency results, this shows that low-frequency sensitivity, whether from low-frequency tuning of CE or from ET, improves both the number of high-redshift BBHs that are detected and how precisely their redshifts are measured, which is what Pop III population inference requires.

\subsubsection{Black Hole Post Merger}
\label{sec:BH_pm}

As detectors become more sensitive, they will capture higher-SNR post-merger (ringdown) signals from the newly formed, perturbed black hole. This signal is a superposition of quasinormal modes (QNMs) whose frequencies and damping times are determined by the remnant's mass and spin \cite{Capano:2020dix, Dreyer:2003bv}. Independently estimating mass and spin from multiple modes enables black hole spectroscopy tests of the "no hair" theorem, since any inconsistency between parameters recovered from different modes would signal a deviation from General Relativity (GR) \cite{Dreyer:2003bv, Berti:2005ys}. Such tests have already been performed on a handful of high-SNR events from the current detectors \cite{Capano:2021etf, Cotesta:2022pci, Siegel:2023lxl, Isi:2019aib, Carullo:2019flw, LIGOScientific:2025obp}, and next-generation observatories are expected to observe hundreds of ringdowns with $SNR>100$, enabling far more rigorous tests \cite{Evans:2023euw, Berti:2016lat}.

\begin{figure}[!ht] 
    \centering
    \includegraphics[width=\columnwidth]{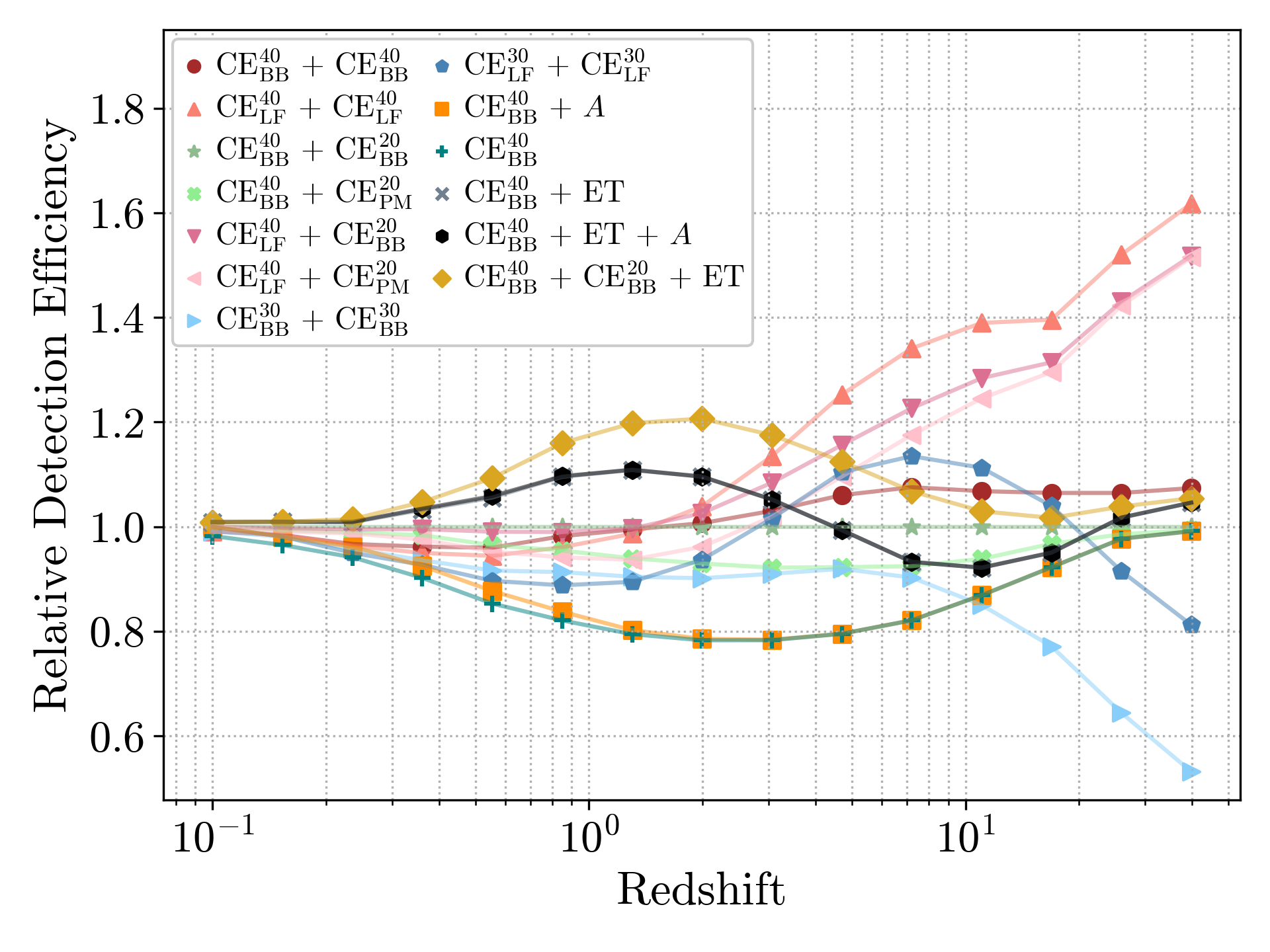}
    \caption{Relative detection efficiency for BBH postmerger detections as a function of redshift. The efficiency is defined as the ratio of detected sources to the total number of injected sources, normalized to the baseline $\text{CE}^{40}_\text{BB} + \text{CE}^{20}_\text{BB}$ network. A detection is counted when the network SNR exceeds 5. Different markers correspond to different detector network configurations. }
        
    \label{fig:pm_BBH}
\end{figure}

For our analysis, we use the same simulated population as the SNR calculations but adopt a post-merger detection criterion of $SNR>5$; the resulting relative detection efficiencies, normalized to the $\text{CE}^{40}_\text{BB} + \text{CE}^{20}_\text{BB}$ baseline, are shown in Figure \ref{fig:pm_BBH}. Performance varies distinctly across redshift: all configurations are comparable out to redshift $\sim 0.2$, but between $\sim 0.2$ and $\sim 3$, ET-incorporating networks outperform the baseline by up to $\sim 20 \%$ while $\text{CE}^{40}_\text{BB}$and $\text{CE}^{40}_\text{BB}$+A underperform it by roughly the same amount. A contributes modestly to detection efficiency up to redshift $\sim 1$, though this contribution becomes negligible at higher redshifts as the post-merger signal shifts to lower frequencies.

At redshifts higher than $\sim 3$, configurations featuring $\text{CE}^{40}_\text{LF}$ become strongly preferred. $\text{CE}^{40}_\text{LF} + \text{CE}^{40}_\text{LF}$ performs up to $\sim 60 \%$ better than the baseline. While the 30 km low-frequency-tuned networks provide a $\sim 15 \%$ advantage between $z=3$ and $z=20$, their performance drops at extreme redshifts, eventually performing $\sim 20 \%$ worse. In contrast, the double 30 km broadband network performs more than $\sim 40 \%$worse than the baseline at high redshift.

Overall, our results indicate that for BBH post-merger studies, networks featuring $\text{CE}^{40}_\text{LF}$ are essential for maintaining sensitivity to the high-redshift population.

\subsection{Neutron Stars}
\label{sec:NSs}

To understand the behavior of matter in neutron stars, gravitational-wave observations of BNS mergers offer two complementary probes of the equation of state (EOS). During inspiral, tidal interactions imprint on the waveform\cite{Flanagan:2007ix, Hinderer:2007mb, Damour:2009wj}, and third-generation observatories will be sensitive enough to extract this signature with high precision \cite{Evans:2023euw, Martynov:2019gvu, Srivastava:2022slt, Huxford:2023qne}. Following merger, the oscillating remnant offers a second, independent window into high-density matter. In this section, we compare how different next-generation networks perform on both tidal deformability estimation during inspiral (Section~\ref{sec:tidal_def}) and post-merger detection (Section~\ref{sec:BNS_pm}).

\subsubsection{Tidal Deformability Estimation with Bayesian Inference}
\label{sec:tidal_def}

To obtain a direct and reliable comparison of how well each network can constrain the neutron star equation of state, we perform full Bayesian parameter estimation on a representative population of BNS sources and compare the resulting tidal deformability constraints across the detector networks and tunings.

In this study, we perform PE on the 100 loudest BNS sources drawn from the population used in our early-warning analysis in \ref{sec:early_waring}. To simulate realistic signals, we inject tidal deformability parameters consistent with the SLy EOS \cite{Douchin:2001sv}, a representative moderately stiff equation of state. All PE analyses are carried out using PyCBC Inference \cite{Biwer:2018osg} similarly to BBH distance estimation in \ref{sec:distance}. For likelihood evaluation, we use heterodyne likelihood \cite{Zackay:2018qdy, Cornish:2021lje, Cornish:2010kf, Narola:2023men, Finstad:2020sok}. Because these sources are extremely loud and long-duration, sky localization can be made very precisely; for simplicity, we therefore fix the sky location. Sampling the individual tidal parameters directly is challenging due to their correlations \cite{Wade:2014vqa}, so instead we sample $\tilde \Lambda$ and $\delta \tilde \Lambda$, the reparameterization of the individual tidal parameters given in equations 14 and 15 in \citet{Lackey:2014fwa} respectively. We adopt uniform priors on both parameters over physically motivated ranges. We also used detector response that is constant across frequencies.

\begin{figure*}[htbp]
    \centering
    \includegraphics[width=0.9\linewidth]{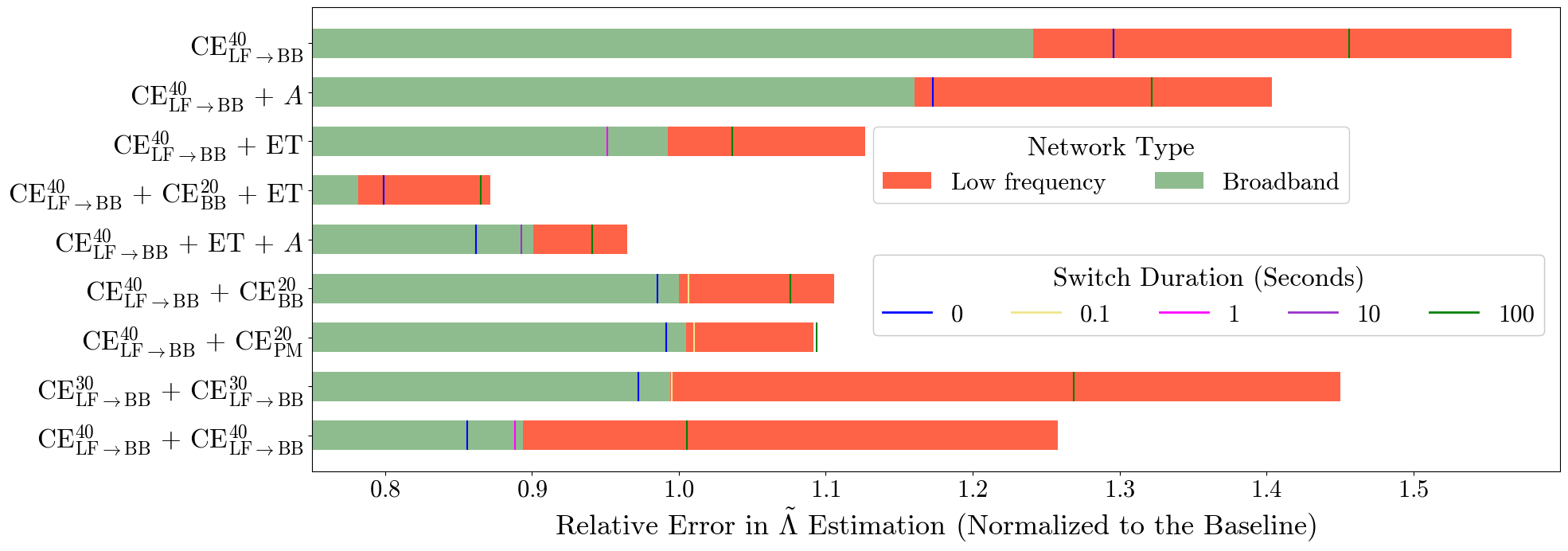}
    \caption{Normalized error in $\tilde \Lambda$ estimation with respect to the baseline ($\text{CE}^{40}_\text{BB} + \text{CE}^{20}_\text{BB}$). The red bar shows the error made in the low-frequency–optimized version of each configuration while estimating tidal deformability. For example, for the configuration with two 40 km (Given as CE40-LF $\to{}$ CE40, CE40-LF $\to{}$ CE40 on the plot) detectors, this corresponds to $\text{CE}^{40}_\text{LF} + \text{CE}^{40}_\text{LF}$. The green bar shows the baseline design of the same configuration (e.g., $\text{CE}^{40}_\text{BB} + \text{CE}^{40}_\text{BB}$ for the double 40 km case). The lines on the bars indicate the error from the dynamic networks, with colors denoting the switch duration, as shown in the legend. For each dynamic networks, calculations performed on 4 different lag values (0, 0.5, 1 and 5 seconds) and only the best performing choice is shown on the figure. The y-axis lists the detector networks. Arrows indicate cases where the detector switched to another configuration if the conditions described in Section \ref{sec:tuning} are met. The x-axis shows the error, calculated as the squared sum of deviations defined by the 90 \% credible interval.}
    \label{fig:tidal_bar}
\end{figure*} 

The resulting relative measurement uncertainties for both static and dynamic configurations are shown in Figure~\ref{fig:tidal_bar}. Broadband-tuned configurations consistently outperform their low-frequency-tuned counterparts, as expected given that tidal information is concentrated at frequencies above where low-frequency tuning is optimized. The size of this gap, however, varies considerably across networks: it is largest for the $\text{CE}^{40}_{LF \to BB}$ and $\text{CE}^{30}_{LF \to BB}$ + $\text{CE}^{30}_{LF \to BB}$. ET-inclusive configurations are the strongest performers in the figure by a wide margin, most notably the network $\text{CE}^{40}_{\text{LF} \to \text{BB}}$, $\text{CE}^{20}_{\text{BB}}$, ET, comfortably beats the baseline. By contrast, $\text{CE}^{40}_{LF \to BB}$ is the weakest network shown, despite using the same core detector as the top performer. Among companion detectors for a $\text{CE}^{40}_{LF \to BB}$, ET provides by far the largest gain, $\text{CE}^{20}_\text{BB}$and $\text{CE}^{20}_\text{PM}$ perform similarly to one another, and A offers the smallest improvement.

Results in Figure~\ref{fig:tidal_bar} indicate that dynamical tuning allows a detector to remain in its low-frequency configuration for nearly the entire inspiral while still constraining tidal deformability substantially better than a static low-frequency-tuned network. This is significant since Pop III BHs highly benefit from the low frequency sensitivity as discussed in the previous sections; dynamical tuning therefore recovers high-frequency information without giving up the low-frequency sensitivity that Pop III BHs benefits from. The gain is also robust to how quickly the transition is executed: even a 100-second switch yields an error much closer to the broadband case than to the low-frequency case, across every network considered. Dynamic tuning thus does not require a rapid or precisely timed transition to be effective, which substantially lowers the instrumental demands on such a capability. $\text{CE}^{40}_{LF \to BB}$ + $\text{CE}^{40}_{LF \to BB}$  illustrates this most clearly, outperforming its own static low-frequency-tuned counterpart by a wide margin even at the slowest switch times, and approaching the performance of $\text{CE}^{40}_\text{BB} + \text{CE}^{40}_\text{BB}$, the best static network considered.

\subsubsection{BNS Post Merger}
\label{sec:BNS_pm}

Beyond the inspiral, the remnant formed in a BNS merger is itself a powerful probe of high-density matter, emitting gravitational waves that encode physical information inaccessible to pre-merger observations, collider experiments, or electromagnetic observations \cite{Evans:2023euw, Ackley:2020atn}. In particular, they may provide evidence for exotic states of matter, such as deconfined quarks \cite{Bauswein:2018bma, Most:2018eaw}. Furthermore, the remnant mass can constrain the maximum mass of neutron stars, which is essential for understanding the neutron star mass distribution \cite{Baumgarte:1999cq, Bauswein:2013jpa}.

\begin{figure*}[htbp]
    \centering
    \includegraphics[width=1.05\linewidth]{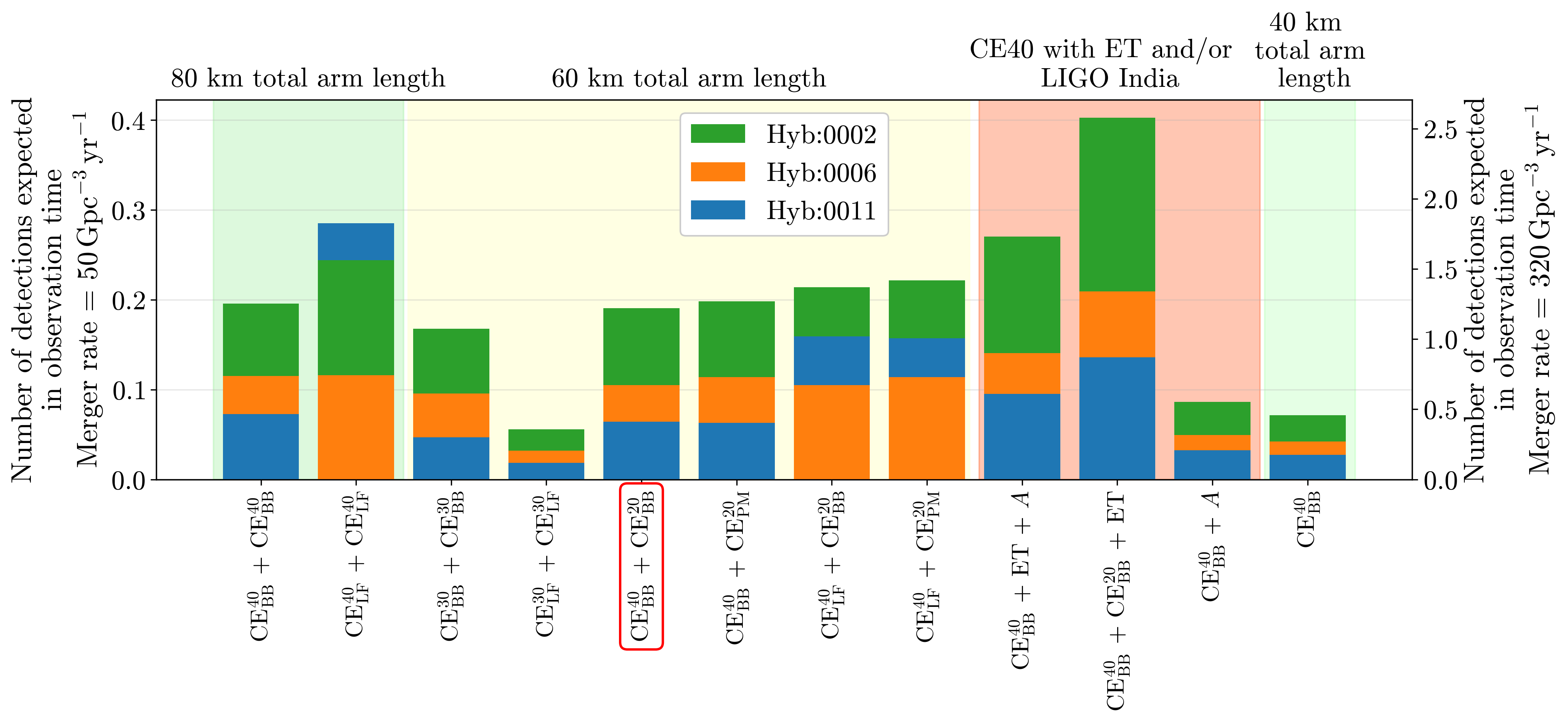}
    \caption{Number of BNS post-merger detections expected in five years of observation. The detection threshold is $SNR > 5$. To account for the uncertainty in the BNS merger rate, two different rates are shown. The left vertical axis corresponds to a rate of $50\,\mathrm{Gpc^{-3}\,yr^{-1}}$, and the right vertical axis corresponds to a rate of $320\,\mathrm{Gpc^{-3}\,yr^{-1}}$. The horizontal axis shows the different networks considered, and different colors show different models used. We used post-merger models from \citet{Gonzalez:2022mgo}. Models Hyb:0002 and Hyb:0006 correspond to equal-mass binaries with component masses of 1.350 $M_\odot$ and 1.375 $M_\odot$, respectively, while Model Hyb:0011 represents an unequal-mass binary with a primary mass of 1.527 $M_\odot$ and a secondary mass of 1.222 $M_\odot$.}
    \label{fig:bns_pm}
\end{figure*}

We performed an analysis similar to that of \citet{Evans:2023euw}. We constructed hybrid waveforms by combining numerical-relativity post-merger simulations with TaylorF2 inspiral templates, aligned via matched filtering. We used three post-merger models from \citet{Gonzalez:2022mgo} as fiducial references, spanning equal-mass (Hyb:0002, Hyb:0006) and unequal-mass (Hyb:0011) configurations (see Figure~\ref{fig:bns_pm} caption for component masses).

For each detector network, we performed a Monte Carlo simulation over sky location, inclination, and polarization angle (N=3000), using frequency-dependent antenna patterns for detectors to account for the breakdown of the long-wavelength approximation above $\sim$800 Hz. We computed the SNR-weighted, orientation-averaged horizon distance with a detection threshold of $SNR > 5$ and converted this to an expected number of detections assuming two different BNS merger rate densities over a 5-year observing period, chosen to reflect the substantial uncertainty in the local BNS merger rate given the limited number of BNS detections to date \cite{Akyuz:2025ype, LIGOScientific:2025pvj}. The first rate, indicated on the left vertical axis, is $50\,\mathrm{Gpc^{-3}\,yr^{-1}}$, while the right vertical axis corresponds to $320\,\mathrm{Gpc^{-3}\,yr^{-1}}$. Unfortunately, under the assumptions adopted in this study, detections are unlikely if the merger rate is as low as $50\,\mathrm{Gpc^{-3}\,yr^{-1}}$.

Previously, it was estimated that the $\text{CE}^{40}_\text{BB} + \text{CE}^{20}_\text{BB} +ET $ network could achieve yearly detections of BNS post-merger signals, assuming a local merger rate of $320\,\mathrm{Gpc^{-3}\,yr^{-1}}$ and Hyb:0002 \cite{Evans:2023euw}. However, newly updated sensitivity curves, reflecting increased signal-extraction cavity lengths, show reduced performance above $1000\,\mathrm{Hz}$ \cite{CE:T2000017}. Consequently, as illustrated in Figure~\ref{fig:bns_pm}, the $\text{CE}^{40}_\text{BB} + \text{CE}^{20}_\text{BB} +ET $ network is now expected to achieve a detection approximately once every two years.

From Figure~\ref{fig:bns_pm}, we observe that the trends across different configurations are generally consistent among all post-merger models. However, in Model Hyb:0006, the difference between $\text{CE}^{40}_\text{BB} + \text{CE}^{40}_\text{BB}$ and $\text{CE}^{40}_\text{LF} + \text{CE}^{40}_\text{LF}$ is very small, whereas in Models Hyb:0011 and Hyb:0002 it is significantly larger. For example, under Model Hyb:0011, $\text{CE}^{40}_\text{LF} + \text{CE}^{40}_\text{LF}$ performs approximately 65\% better than $\text{CE}^{40}_\text{BB} + \text{CE}^{40}_\text{BB}$, making Hyb:0011 the best-performing model for the $\text{CE}^{40}_\text{LF} + \text{CE}^{40}_\text{LF}$ configuration. Nevertheless, since Model Hyb:0011 performs substantially worse in other detector configurations, the best overall results are obtained with Model Hyb:0002.

For comparisons between different detector networks, we focus on the most optimistic case, Model Hyb:0002. From the figure, we see that even with a high merger rate, detection with a single 40 km detector, with or without LIGO India, is unlikely, as is $\text{CE}^{30}_\text{LF} + \text{CE}^{30}_\text{LF}$. Among the 80 km total arm-length networks, $\text{CE}^{40}_\text{LF} + \text{CE}^{40}_\text{LF}$ performs $\sim$25\% better than $\text{CE}^{40}_\text{BB} + \text{CE}^{40}_\text{BB}$. This difference is driven by the noise curves around 3 kHz. Although the broadband configuration generally provides better high-frequency sensitivity, $\text{CE}^{40}_\text{LF}$ has superior sensitivity specifically at 3 kHz.

For the 60 km total arm-length networks, the advantage of the post-merger-tuned 20 km detector over the broadband 20 km detector is negligibly small. The best results are obtained when CE operates together with ET. The baseline $\text{CE}^{40}_\text{BB} + \text{CE}^{20}_\text{BB}$ operating with ET performs roughly twice as well as the corresponding baseline configuration without ET.

In summary, for post-merger detection, $\text{CE}^{40}_\text{LF} + \text{CE}^{40}_\text{LF}$ is the preferred configuration among the 80 km total arm-length networks. For 60 km networks, any 40 km + 20 km combination outperforms the double 30 km networks, while the 20 km post-merger tuning has a negligible effect. Moreover, ET's contribution is very significant for this science goal.

\section{Conclusion and Discussion}

We have investigated different third-generation detector configurations and explored the potential benefits of dynamical tuning. Using a range of CE network designs, frequency and dynamical tunings, we evaluated how such strategies could enhance the scientific reach of third-generation detectors, and how dynamical tuning can maximize our understanding of BNS sources.

Our results indicate that dynamical tuning can effectively combine the advantages of low-frequency and broadband detector configurations. Low-frequency sensitivity improves early warning capability and enhances the detectability of high-redshift binary black hole systems, while broadband sensitivity is required for precise measurements of neutron-star tidal deformability. By switching between configurations in response to an incoming signal, dynamic tuning can preserve many of the benefits of low-frequency operation while maintaining performance comparable to broadband configurations for tidal deformability measurements. In several cases, dynamically tuned networks achieve performance equal to or better than their static counterparts, demonstrating that dynamic tuning is a promising approach for addressing competing science goals. the switch itself adds negligible dead time, consuming only about 0.2\% of the total observation time in the slowest-switching case.

We also examined a recently updated post-merger tuning for $\text{CE}^{20}_\text{PM}$ and find limited motivation for adopting it. It provides no measurable improvement in BBH detection efficiency over the standard 20 km broadband tuning, and at most a negligible gain in BNS post-merger detectability. Given the added operational complexity of a dedicated post-merger tuning, we do not find sufficient benefit to justify its inclusion in future CE network designs under the assumptions adopted here. For BNS post-merger detection, low-frequency tuning instead proves advantageous among the 80 km networks, with $\text{CE}^{40}_\text{LF} + \text{CE}^{40}_\text{LF}$ yielding roughly 25\% more detections than $\text{CE}^{40}_\text{BB} + \text{CE}^{40}_\text{BB}$. Although the broadband configuration provides better sensitivity across most of the kilohertz band, $\text{CE}^{40}_\text{LF}$ is more sensitive in a narrow region around 3 kHz, and this feature drives the improvement.

For networks with a total CE arm length of 60 km, our results generally favor a configuration consisting of one 40 km detector and one 20 km detector over a double 30 km detectors. $\text{CE}^{40}_\text{BB} + \text{CE}^{20}_\text{BB} $ provides comparable or superior performance across most of the metrics considered, including early warning, binary black hole detection efficiency, post-merger detectability, and tidal deformability measurements. Furthermore, dynamic tuning is easier to implement in this configuration because only the 40 km detector must be reconfigured. These results support the current baseline CE design as an effective balance between scientific performance and future upgrade flexibility.

Our analysis also highlights the importance of detector network composition. Across most science cases, the inclusion of LIGO India at $A^\#$ sensitivity provides only marginal improvements because of its comparatively limited low-frequency sensitivity. In contrast, the addition of the ET substantially improves performance, with gains ranging from roughly 40\% to factors of several depending on the science objective. These results emphasize the scientific value of a global third-generation detector network and the importance of international collaboration. It is important to note that adding another detector to the network significantly increases the precision of sky localization. 

Several limitations should be noted. Our dynamic tuning model assumes stationary detector noise within each configuration and approximates the transition between configurations through an effective power spectral density constructed using the stationary phase approximation. We further assume complete loss of sensitivity during the switching interval, providing a conservative estimate of performance. A realistic implementation would require detailed modeling of detector control systems, transition dynamics, low-latency parameter estimation, and operational constraints. In addition, our tidal deformability analysis adopts constant detector response across all frequencies and reports relative performance between detector networks rather than absolute parameter uncertainties. These effects should be investigated in future studies.

Overall, our findings demonstrate that dynamical tuning is a promising strategy for future gravitational-wave observatories. By enabling detectors to adapt their sensitivity in response to incoming signals, dynamic tuning offers a potential pathway toward simultaneously optimizing multiple science goals that would otherwise require competing detector configurations. Although significant technical challenges remain, the scientific gains identified in this study motivate further investigation of dynamical tuning for CE.

\section*{Data Availability}
The data and scripts supporting the findings of this article are openly
available at \url{https://github.com/sugwg/CE_dynamical_tuning}~\cite{CE_dyn_tuning_release}.

\acknowledgments 
AA acknowledges support from NSF award PHY-2207264 and NASA award 80NSSC26K0815 issued through the Fermi Guest Investigator Program. AHN acknowledges support from NSF award PHY-2309240. AA and AHN acknowledge Syracuse University for computational resources provided by the Orange Grid / SUGWG High-Throughput Computing cluster, which is supported by NSF award ACI-1341006. AA also thanks Stefan Ballmer, Collin Capano, Alex Correia, Vikas Jadhav Y, Keisi Kacanja, Labani Roy, Kanchan Soni and Ananya Bandopadhyay for valuable discussions, feedback, and insights throughout various aspects of this work.

%

\end{document}